\documentclass[aps,prd,twocolumn,superscriptaddress,nofootinbib,amsmath,amssymb,floatfix,longbibliography]{revtex4-2}
\usepackage{graphicx}
\usepackage{bm}
\usepackage[hidelinks]{hyperref}
\usepackage{orcidlink}
\graphicspath{{figures/}{./}}
\newcommand{\safeincludegraphics}[2][]{\IfFileExists{figures/#2}{\includegraphics[#1]{figures/#2}}{\IfFileExists{#2}{\includegraphics[#1]{#2}}{\fbox{\parbox{0.8\linewidth}{\centering Missing file: \texttt{\detokenize{#2}}}}}}}
\newcommand{\dd}{\mathrm{d}}
\newcommand{\ee}{\mathrm{e}}
\newcommand{\RR}{\mathcal R}
\newcommand{\HH}{\mathcal H}
\begin{document}
\title{Tachyonic Criticality and Exact Stability Thresholds of Einasto Dark Matter Black Holes}
\author{Erdem Sucu\,\orcidlink{0009-0000-3619-1492}}
\email[Email: ]{erdemsc07@gmail.com}
\affiliation{Department of Physics, Eastern Mediterranean University, Famagusta, North Cyprus, via Mersin 10, T\"urkiye}
\author{\.{I}zzet Sakall{\i}\,\orcidlink{0000-0001-7827-9476}}
\email[Email: ]{izzet.sakalli@emu.edu.tr}
\affiliation{Department of Physics, Eastern Mediterranean University, Famagusta, North Cyprus, via Mersin 10, T\"urkiye}

\begin{abstract}
Regular black holes supported by matter carry Ricci curvature outside the horizon, so a scalar field coupled to that curvature can become unstable where the minimally coupled field cannot. We aim to determine when this happens for the black hole supported by an exponential Einasto density profile, and to phrase the answer in observable terms. The new element is the sign change of the curvature at a fixed radius, which opens two instability channels, one for each sign of the coupling, mirroring the scalarization channels of neutron stars with the radial order reversed. We obtain the exact interval of stable couplings variationally from a self-adjoint radial problem and compute its endpoints from zero-frequency scalar clouds. The negative endpoint follows an inverse-square law where the positive-curvature shell emerges from the horizon and equals the Breitenlohner--Freedman value at extremality, which we prove by a global positivity argument. Growth rates are mapped over the plane of halo scale and coupling and converted to physical units: unstable modes of an object as massive as Sagittarius A* grow within minutes to an hour. The shadow stays inside the Event Horizon Telescope uncertainty for every halo scale, whereas the pulsar-timing limit on the coupling closes the negative channel except in a narrow band next to extremality.
\end{abstract}
\maketitle
\section{Introduction}\label{sec:intro}
Horizon-scale images of M87$^*$ and Sgr~A$^*$, stellar orbits in the Galactic Center and pulsar timing now reach the regime where matter around a compact object, and fields coupled to it, leave measurable traces \cite{Errehymy2026,GRAVITY2024,Zhao2022}. A regular black hole held up by matter is a natural target for such tests, because a finite curvature at its center does not by itself establish the dynamical viability of the geometry. Regular solutions of Einstein's equations have been obtained by replacing the Schwarzschild singularity with a de Sitter-like core, by introducing nonlinear electromagnetic sources, and by allowing more general interior structures \cite{Dymnikova1992,Hayward2006,Borde1997,Ayon1998,Bronnikov2001,Simpson2019,Lan2023}. The matter supporting these solutions also changes the curvature in the exterior. A scalar field coupled to the Ricci scalar can therefore probe aspects of the geometry that are absent from the minimally coupled wave equation.

The Einasto distribution was introduced as a phenomenological description of the spatial density of matter \cite{Einasto1965,Retana2012,Baes2022}. Its use as a relativistic source requires a specification of the stress tensor in addition to the density. Konoplya and Zhidenko \cite{Konoplya2026} constructed regular, asymptotically flat black holes by imposing a vacuum-like radial equation of state on a spherical halo. Their exponential profile admits a simple analytic metric and a degenerate horizon at a finite value of the halo scale. A related Einasto-core construction of the Dymnikova geometry was presented in Ref.~\cite{Alshammari2025}. Konoplya and Zhidenko established stability in the axial gravitational sector and calculated the optical properties of their solutions. Related investigations of black holes in matter environments \cite{Cardoso2022,Konoplya2022} and calculations of test-field spectra and transmission coefficients \cite{Bolokhov2026,Skvortsova2026}, together with axial gravitational spectroscopy \cite{Lutfuoglu2026}, motivate a separate question: does the curvature of this halo permit scalar instabilities that are absent when the coupling is minimal?

The no-hair results for stationary black holes constrain minimally coupled scalar fields under well-defined assumptions \cite{Bekenstein1972,Bekenstein1995,Mayo1996,Sotiriou2012}. They do not prohibit a negative effective squared mass induced by matter or curvature. Curvature-induced tachyonic instabilities also play a role in  early-universe cosmology, where they can provide a mechanism 
for the nonthermal production of dark matter after inflation 
\cite{Laverda:2026slq}. Spontaneous scalarization, originally studied in scalar-tensor models of compact stars \cite{Damour1993}, provides a useful framework for understanding such an instability \cite{DonevaReview}. Matter-induced scalarization in black-hole environments was investigated in Refs.~\cite{Cardoso2013a,Cardoso2013b}, while Ricci-induced scalarization in non-Ricci-flat black-hole backgrounds was considered in Ref.~\cite{Herdeiro2019}. Other mechanisms involve a coupling to the Gauss--Bonnet invariant or to a Maxwell field \cite{Silva2018,Doneva2018,Antoniou2018,Herdeiro2018}. The nonlinear development of the instability is a separate dynamical problem \cite{Doneva2021}.

The closest astrophysical relative of the present problem is the neutron star. In scalar-tensor gravity the scalar couples to the trace $T$ of the matter stress tensor, and the sign of $T$ decides which sign of the coupling is dangerous. Ordinary stellar matter has $T<0$, which gives the classic scalarization window that pulsar timing has closed \cite{Damour1993,Zhao2022}. In the cores of sufficiently compact stars the pressure can exceed one third of the energy density, $T$ turns positive, and the opposite sign of coupling becomes unstable \cite{Mendes2016}; the compactness at which this happens, $\mathcal C\simeq0.262$, hardly depends on the equation of state \cite{Podkowka2018}. The Einasto-supported black hole realizes the same two-channel structure with the radial order reversed, and with a horizon in place of a stellar center. This correspondence lets the couplings found below be set against measured bounds.

Here we retain the geometry of Ref.~\cite{Konoplya2026} and study a scalar with a quadratic Ricci coupling. In contrast to the standard ringdown problem \cite{Kokkotas1999,Berti2009,KZ2011}, we focus on the negative spectrum of the radial operator and its boundary at zero energy. The essential feature is a sign change of the Ricci scalar. It produces an attractive contribution for positive coupling in the outer region and, provided the event horizon lies sufficiently far inside, a second attractive contribution for negative coupling near the horizon. We derive an exact variational characterization of the interval of mode stability, give computable sufficient bounds, locate the zero-energy configurations numerically, and examine the near-horizon instability at extremality. We then convert the results to physical units for stellar-mass and supermassive objects, map the growth rate over the plane of halo scale and coupling, and confront the geometry with the Event Horizon Telescope (EHT) shadow sizes, the stellar-orbit mass limit and the pulsar-timing and collider bounds on the coupling. The massless monopole is the main focus because its stability implies stability of all higher multipoles and nonnegative scalar masses. Selected massive and higher-multipole thresholds test this ordering. The two signs of coupling are not a new scalarization mechanism: any sufficiently regular background with Ricci curvature of both signs in its exterior can admit both channels by the variational argument below. What is specific to the exponential Einasto solution is the geometric boundary of the negative branch, its scaling law, and the exact relation between the extremal BF bound and the global negative-coupling threshold.

The paper is organized as follows. Section~\ref{sec:geometry} reviews the geometry and the sign change of its curvature. Section~\ref{sec:scalar} sets up the scalar problem and Sec.~\ref{sec:criteria} gives the analytical criteria. Sections~\ref{sec:clouds} and \ref{sec:growth} contain the numerical thresholds and growth rates, and Sec.~\ref{sec:extremal} treats the extremal throat. Section~\ref{sec:astro} gives the physical scales and the comparison with observations, and Sec.~\ref{sec:conclusions} summarizes the results.

We use $G=c=\hbar=1$ and the metric signature $(-,+,+,+)$, restoring units in Sec.~\ref{sec:astro}. Throughout, stability refers to the absence of exponentially growing scalar modes. It does not imply stability of the full halo--gravity system or boundedness of transverse derivatives on an extremal horizon.

\section{Background geometry and curvature sign change}\label{sec:geometry}
The line element is
\begin{equation}
 \dd s^2=-f(r)\dd t^2+\frac{\dd r^2}{f(r)}+r^2\dd\Omega^2,
 \label{metric}
\end{equation}
where we adopt Eq.~(20) of Ref.~\cite{Konoplya2026}:
\begin{equation}
 f(r)=1-\frac{2M}{r}+\frac{M}{r}\left(2+\frac{2r}{h}+\frac{r^2}{h^2}\right)\ee^{-r/h}.
 \label{f}
\end{equation}
The density and pressures satisfy
\begin{align}
 \rho&=\frac{M}{8\pi h^3}\ee^{-r/h},\qquad P_r=-\rho,\\
 P_t&=-\rho-\frac{r}{2}\rho'=\left(\frac{r}{2h}-1\right)\rho.
 \label{pressure}
\end{align}
Thus $M=4\pi\int_0^\infty r^2\rho\dd r$ is the total mass. The trace of the Einstein equations, $R=-8\pi T^\mu{}_{\mu}$, yields
\begin{equation}
 R=\frac{M}{h^3}\left(4-\frac{r}{h}\right)\ee^{-r/h}.
 \label{ricci}
\end{equation}
This agrees with the Ricci scalar in Eq.~(22) of Ref.~\cite{Konoplya2026}. The change of sign at $r=4h$ follows directly from the anisotropic pressure, rather than from a new scalar interaction.

Define
\begin{equation}
 x=\frac{r}{h},\quad a=\frac{h}{M},\quad P(x)=1-\ee^{-x}(1+x+x^2/2).
\end{equation}
The metric and curvature become
\begin{equation}
 F(x)=1-\frac{2P(x)}{ax},\qquad \RR(x)=h^2R=\frac{(4-x)\ee^{-x}}{a}.
 \label{dimless}
\end{equation}
The two horizons coalesce when $F=F'=0$ (a prime on $F,P,\RR$ denotes $\dd/\dd x$). Eliminating $a$ gives
\begin{equation}
 \ee^{x_e}=1+x_e+\frac{x_e^2}{2}+\frac{x_e^3}{2},\qquad a_e=x_e^2\ee^{-x_e}.
 \label{ext}
\end{equation}
The nonzero root is unique: the numerator of the derivative of $2P/x$ is proportional to $xP'-P$, whose derivative is $xP''=x^2(2-x)\ee^{-x}/2$. It increases up to $x=2$ and decreases thereafter to $-1$. Hence the function $2P/x$ has a single maximum. Numerically,
\begin{equation}
 \begin{gathered}x_e=3.38363428,\quad a_e=0.38839456,\\ r_e/M=1.31418514.\end{gathered}
\end{equation}
For $0<a<a_e$ the exterior is $x>x_+(a)>x_e$, where $F>0$ and $F'>0$. A second geometric scale is determined by $x_+=4$:
\begin{equation}
 a_4=\frac{1-13\ee^{-4}}{2}=0.3809483472.
 \label{a4}
\end{equation}
For $a\leq a_4$, $R\leq0$ throughout the exterior. For $a_4<a<a_e$, both signs occur. Equation~\eqref{a4} is an exact boundary for the availability of the negative-coupling instability channel, not the threshold for instability at a fixed finite coupling.

\section{Nonminimally coupled scalar field}\label{sec:scalar}
We consider a real scalar field on the fixed background. Its quadratic action is \cite{Wald1994,Herdeiro2019}
\begin{equation}
 S_\Phi=-\frac12\int\dd^4x\sqrt{-g}\left[g^{\mu\nu}\partial_\mu\Phi\partial_\nu\Phi+(\mu^2+\xi R)\Phi^2\right],
 \label{action}
\end{equation}
where $\mu\geq0$ and $\xi$ is dimensionless. With this sign convention, the conformal coupling in four dimensions is $\xi=1/6$. Variation with respect to the scalar gives
\begin{equation}
 (\Box-\mu^2-\xi R)\Phi=0.
 \label{kg}
\end{equation}
The scalar stress tensor and its nonminimal metric variation start at quadratic order in $\Phi$ around $\Phi=0$. Hence the fixed-background equation is consistent at linear order, provided the supporting matter has no additional linear coupling to the scalar. A nonlinear scalarized branch cannot be inferred without specifying the full matter dynamics and solving the coupled equations.

Writing $\Phi=\ee^{-i\omega t}Y_{\ell m}(\theta,\varphi)u(r)/r$ and $\dd r_*/\dd r=1/f$ yields the conventional Schr\"odinger form \cite{Berti2009,KZ2011}
\begin{align}
 \HH_\ell u&=\omega^2u,\qquad \HH_\ell=-\frac{\dd^2}{\dd r_*^2}+V_\ell,\\
 V_\ell&=f\left[\frac{\ell(\ell+1)}{r^2}+\frac{f'}{r}+\mu^2+\xi R\right].
 \label{potential}
\end{align}
Here $f'=\dd f/\dd r$. Both $r_*$ endpoints lie at infinity on the real line. The potential is real and bounded for each fixed exterior, vanishes at the horizon, and tends to $\mu^2$ at spatial infinity. The operator with initial domain $C_c^\infty(\mathbb R)$ is essentially self-adjoint, and its closure has essential spectrum $[0,\infty)$ by the standard theory of bounded Schr\"odinger potentials with asymptotically constant limits \cite{ReedSimon1978}. A mode with $\operatorname{Im}\omega>0$ satisfying ingoing behavior at the horizon and the decaying (analytically continued outgoing) condition at infinity belongs to $L^2(\dd r_*)$. Self-adjointness forces $\omega^2$ to be real, so such a mode has $\omega=i\sigma$, $\sigma>0$. Consequently the instability question is a negative-eigenvalue problem, not an ordinary search for damped quasinormal frequencies.

\section{Analytical mode-stability criteria}\label{sec:criteria}
The radial operator is self-adjoint with essential spectrum on the nonnegative half-line, so the whole stability question reduces to the sign of one quadratic form. This section extracts what can be said about that sign without solving a differential equation. A local condition and an integrated bound give intervals of the coupling on which no growing mode exists; a variational statement then fixes the exact interval, and a scaling limit gives the law by which the negative endpoint diverges when the positive-curvature shell first emerges from the horizon.

\subsection{Quadratic form and sufficient intervals}
Introduce $\phi=u/r$. For compactly supported test functions, an integration by parts gives
\begin{equation}
 \begin{aligned}\langle u,\HH_\ell u\rangle=\int_{r_+}^\infty\!\big[&r^2f|\phi'|^2\\ &+\left(\ell(\ell+1)+r^2\mu^2+\xi r^2R\right)|\phi|^2\big]\dd r.\end{aligned}
 \label{energy}
\end{equation}
The identity extends by closure to the quadratic-form domain. It is equivalent to an $S$-deformation with $S=-f/r$ in the convention $\widetilde V=V+\dd S/\dd r_*-S^2$ \cite{Kimura2017,Kimura2019}. The deformed potential is $f[\ell(\ell+1)/r^2+\mu^2+\xi R]$. Thus
\begin{equation}
 \mu^2+\frac{\ell(\ell+1)}{r^2}+\xi R(r)\geq0\quad (r>r_+)
 \label{local}
\end{equation}
is sufficient, but not necessary, for mode stability. In particular, minimal coupling is stable, and $a\leq a_4$ is stable for every $\xi\leq0$. The ordering
\begin{equation}
 \HH_\ell(\mu,\xi)\geq\HH_0(0,\xi)
 \label{ordering}
\end{equation}
holds as a form inequality because the angular and mass terms are nonnegative. The massless monopole therefore gives the most restrictive stability interval.

A finite sufficient interval exists even though the curvature changes sign. For nonextremal geometries set $m=\mu h$ and write the dimensionless quadratic form (up to a positive factor) as
\begin{align}
 A[\phi]&=\int_{x_+}^\infty\left[x^2F|\phi_x|^2+(\ell(\ell+1)+m^2x^2)|\phi|^2\right]\dd x,\\
 B[\phi]&=\int_{x_+}^\infty x^2\RR|\phi|^2\dd x,\qquad Q_\xi=A+\xi B.
 \label{AB}
\end{align}
An explicit sufficient condition follows from the weighted Cauchy--Schwarz inequality:
\begin{equation}
 |\phi(x)|^2\leq A[\phi]J(x),\qquad J(x)=\int_x^\infty\frac{\dd y}{y^2F(y)}.
 \label{hardy}
\end{equation}
Defining $\RR_\pm=\max(\pm\RR,0)$ and
\begin{equation}
 C_\pm=\int_{x_+}^\infty x^2\RR_\pm(x)J(x)\dd x,
 \label{C}
\end{equation}
one obtains
\begin{equation}
 -\frac1{C_+}\leq\xi\leq\frac1{C_-}\quad\Longrightarrow\quad \HH_\ell\geq0.
 \label{bounds}
\end{equation}
We take $1/0=+\infty$. The logarithmic divergence of $J$ at a simple horizon is integrable in Eq.~\eqref{C}; its asymptotic behavior is $J\sim1/x$, while $\RR$ decreases exponentially. Therefore $C_\pm$ are finite for every nonextremal black hole. This gives a nonzero open interval about minimal coupling without requiring the potential itself to be positive. The bound is derived for a simple horizon; $C_+$ need not remain finite at extremality.

\subsection{Exact thresholds and the opening of the negative branch}
The set of couplings for which $Q_\xi\geq0$ is an intersection of closed half-lines and is therefore a closed interval. Its endpoints are
\begin{align}
 \xi_c^+&=\inf_{B[\phi]<0}\frac{A[\phi]}{-B[\phi]},\\
 \xi_c^-&=-\inf_{B[\phi]>0}\frac{A[\phi]}{B[\phi]}.
 \label{critical}
\end{align}
The infima are taken over nonzero compactly supported smooth functions in the exterior; an empty set yields the corresponding infinite endpoint. The exact mode-stability criterion is
\begin{equation}
\xi_c^-\leq\xi\leq\xi_c^+.
 \label{exact}
\end{equation}
Outside this interval, a test function makes the quadratic form negative, and the min--max principle implies a negative discrete eigenvalue \cite{ReedSimon1978,Simon1976,Simon1977}. Conversely, every coupling inside the interval makes the form nonnegative. These statements require neither monotonicity of the ground-state eigenvalue throughout the full coupling axis nor a sign-definite weight.

Since $\RR<0$ for all sufficiently large $x$, a compactly supported function in that region gives $B<0$ and proves $\xi_c^+<\infty$ for every $a>0$. A corresponding test in $x_+<x<4$ proves $\xi_c^->-\infty$ if and only if $a>a_4$. Equations~\eqref{bounds} and \eqref{critical} give $\xi_c^-\leq-1/C_+$ and $\xi_c^+\geq1/C_-$. As $a\downarrow a_4$ from above, the positive-curvature support shrinks to zero and $C_+\to0$. Indeed, if $\delta=4-x_+$, the local integrand is bounded by a constant times $(\delta-y)(1+|\ln y|)$ with $y=x-x_+$. This establishes $\xi_c^-\to-\infty$ without a numerical extrapolation. For a fixed finite coupling the Schwarzschild limit is also stable: $R$ vanishes exponentially outside the horizon and the sufficient interval expands. At $a=0$ the Ricci coupling drops out entirely.

\begin{figure*}[t]
\centering
\safeincludegraphics[width=0.98\textwidth]{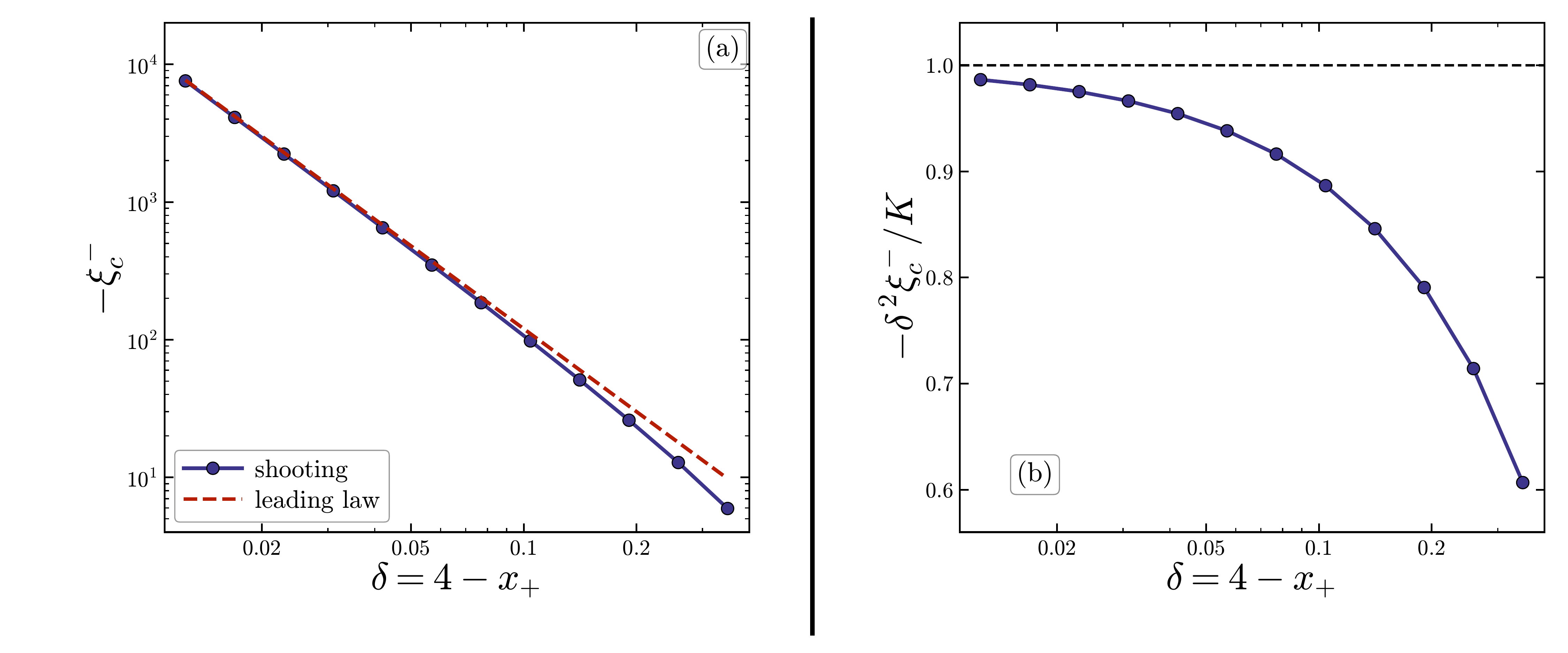}
\caption{Negative critical coupling near $a_4$. (a) Shooting thresholds and the leading inverse-square law of Eq.~\eqref{scaling}. (b) Their ratio, which tends to unity as $\delta\to0$.}
\label{fig:scaling}
\end{figure*}

A sharper result follows near $a_4$. Let $\delta=4-x_+$ and $y=(x-x_+)/\delta$. For fixed $y$ and $\delta\downarrow0$, the kinetic and curvature coefficients have the expansions
\begin{align}
 p&=16F'_4\delta y+O(\delta^2),\\
 w&=16\ee^{-4}\delta(1-y)/a_4+O(\delta^2),
\end{align}
where $F'_4=F'(4;a_4)=(1-45\ee^{-4})/(8a_4)>0$. For the massless monopole and negative coupling define
\begin{equation}
 \lambda=\frac{-\xi\delta^2}{K},\qquad K=\frac{\ee^4-45}{8}.
\end{equation}
After division by $16F'_4$ the limiting form is
\begin{equation}
 q_\lambda[v]=\int_0^\infty\left[y|v'|^2+\lambda(y-1)|v|^2\right]\dd y.
 \label{scalform}
\end{equation}
The regular endpoint is $y=0$. Completing the square gives
\begin{equation}
 q_\lambda=\int_0^\infty y|v'+\sqrt\lambda v|^2\dd y+(\sqrt\lambda-\lambda)\int_0^\infty|v|^2\dd y.
\end{equation}
At $\lambda=1$ the nodeless zero solution is $v=\ee^{-y}$. For $\lambda>1$, $v=\exp(-\sqrt\lambda y)$ has negative form; compact cutoffs approximate this trial function in the form norm. For $0<\lambda<1$ the limiting form has a strictly positive lower bound in $L^2(\dd y)$. To transfer this bound to the original exterior, split at a fixed $L>1$ and impose natural (Neumann) conditions on the two subintervals for a lower form bound. Beyond $L$ the curvature contribution has the stabilizing sign. On $[0,L]$ the scaled coefficients converge uniformly relative to the kinetic weight $y$, and uniformly in the potential term. The lowest Neumann eigenvalue of the limiting form on $[0,L]$ tends to $\sqrt\lambda-\lambda$ as $L\to\infty$: the increasing potential bounds the mass of a low-energy state at large $y$, and the weighted kinetic term gives compactness on bounded intervals (equivalently, set $y=s^2$ to obtain a radial two-dimensional form). Hence a sufficiently large fixed $L$ yields a positive lower bound before taking $\delta\to0$. For $\lambda>1$ the compact negative trial survives the same limit. These two comparisons locate the leading threshold:
\begin{equation}
\xi_c^-=-\frac{\ee^4-45}{8(4-x_+)^2}[1+o(1)].
 \label{scaling}
\end{equation}
Since $a=2P(x_+)/x_+$, $a-a_4=a_4F'_4\delta+O(\delta^2)$; the same exponent is obtained in $a-a_4$. Figure~\ref{fig:scaling} tests Eq.~\eqref{scaling}: the ratio $-\delta^2\xi_c^-/K$ rises from $0.8911$ at $\delta=0.1$ to $0.9865$ at $\delta=0.0125$. The scaling is set by the vanishing radial extent and amplitude of the attractive curvature contribution, rather than by extremality.

\section{Static scalar clouds and numerical thresholds}\label{sec:clouds}
At zero frequency the equation is
\begin{equation}
 \frac{\dd}{\dd x}\left(x^2F\frac{\dd\phi}{\dd x}\right)-\left[\ell(\ell+1)+m^2x^2+\xi x^2\RR\right]\phi=0.
 \label{static}
\end{equation}
For a simple horizon the regular solution is normalized to $\phi(x_+)=1$. Its derivative is fixed by the field equation:
\begin{equation}
 \phi_x(x_+)=\frac{\ell(\ell+1)/x_+^2+m^2+\xi\RR(x_+)}{F'(x_+)}.
 \label{horbc}
\end{equation}
The other independent solution is logarithmically singular and is excluded. In the massless case the asymptotic solution has a growing part proportional to $x^\ell$ and a decaying part proportional to $x^{-\ell-1}$. A scalar cloud is obtained when the growing coefficient vanishes, as in other linear onset calculations \cite{Herdeiro2019,Hod2020}. For $m>0$ the growing exponential must instead be removed. These boundary conditions do not impose an arbitrary finite-radius mirror.

For $m=\ell=0$ the asymptotic Schwarzschild equation can be integrated explicitly. Define $j=x^2F\phi_x$; beyond the exponentially small matter tail,
\begin{equation}
 \phi(x)=A_\infty+\frac{aj_\infty}{2}\ln\left(1-\frac{2}{ax}\right).
 \label{tail}
\end{equation}
Accordingly we extract $A_\infty$ from the solution and flux at a finite matching radius $X$, where $X=\max(60,x_++45)$ in our calculation. A cloud corresponds to $A_\infty=0$. Such a threshold state is not a normalizable negative-energy bound state: its radial variable $u$ tends to a nonzero constant at the horizon, and for the massless monopole also at infinity. It is a zero-energy resonance of the radial operator.

We integrate Eq.~\eqref{static} in the coordinate $t_x=\ln(x-x_+)$, using $\phi$ and $j$ as dependent variables. Initial data are evaluated from the first-order regular expansion at $x=x_++\epsilon\min(1,x_+-x_e)$. The integration uses an adaptive eighth-order Dormand--Prince algorithm and bracketed root finding \cite{Hairer1993}. The zero of $A_\infty$ is approached from $\xi=0$ on each allowed sign branch. Nodelessness of the threshold solution provides a useful check: a positive static solution gives a ground-state representation $Q_{\xi_c}[\phi_c v]=\int x^2F\phi_c^2|v'|^2\dd x\geq0$ for compactly supported $v$. At such a solution $A[\phi_c]+\xi_cB[\phi_c]=0$ after integration by parts, with vanishing endpoint terms. Cutoff approximations show that moving beyond this coupling in the sign direction that lowers the form produces a negative eigenvalue. This identifies the nodeless cloud as the first onset, rather than an excited resonance.

\begin{table*}[t]
\centering
\caption{Massless monopole critical couplings and outer horizon radii. The negative-coupling endpoint is $-\infty$ when $x_+\geq4$. Values are rounded to the displayed precision; the near-extremal entries are for simple horizons, not the exactly extremal geometry.}
\label{tab:critical}
\begin{tabular}{cccc}
\hline\hline
$\bm{a=h/M}$ & $\bm{x_+}$ & $\bm{\xi_c^-}$ & $\bm{\xi_c^+}$\\
\hline
0.100000 & 19.999991 & $-\infty$ & 44394.0\\
0.200000 & 9.971655 & $-\infty$ & 22.91319\\
0.300000 & 6.345161 & $-\infty$ & 3.16678\\
0.350000 & 5.003829 & $-\infty$ & 1.98235\\
0.370000 & 4.412884 & $-\infty$ & 1.80594\\
0.380000 & 4.042137 & $-\infty$ & 1.84371\\
$a_4$ & 4.000000 & $-\infty$ & 1.85855\\
0.385000 & 3.786988 & $-$20.25045 & 1.96961\\
0.388000 & 3.515806 & $-$2.21777 & 2.13396\\
0.388300 & 3.447701 & $-$1.28633 & 2.15565\\
0.388380 & 3.408630 & $-$0.84393 & 2.16160\\
$a_e(1-10^{-5})$ & 3.396523 & $-$0.69316 & 2.16240\\
$a_e(1-10^{-6})$ & 3.387705 & $-$0.54792 & 2.16266\\
\hline\hline
\end{tabular}
\end{table*}

\begin{figure*}[t]
\centering
\safeincludegraphics[width=0.98\textwidth]{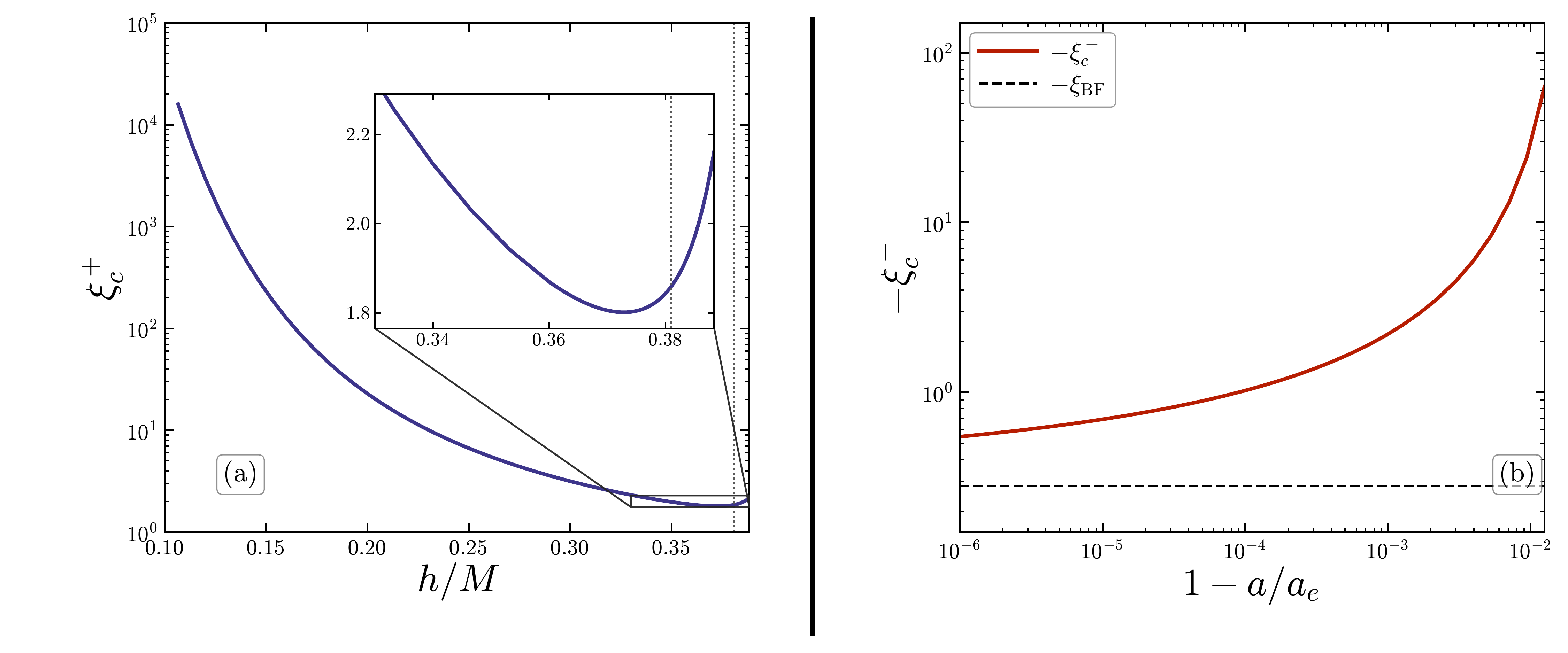}
\caption{Critical couplings of the massless monopole. (a) Positive branch against the halo scale; the dotted vertical line marks $a_4$ and the inset enlarges the shallow minimum near $h/M\simeq0.37$. (b) Magnitude of the negative branch as the extremal limit is approached; the dashed line is the Breitenlohner--Freedman value.}
\label{fig:thresholds}
\end{figure*}
\begin{figure*}[t]
\centering
\safeincludegraphics[width=0.98\textwidth]{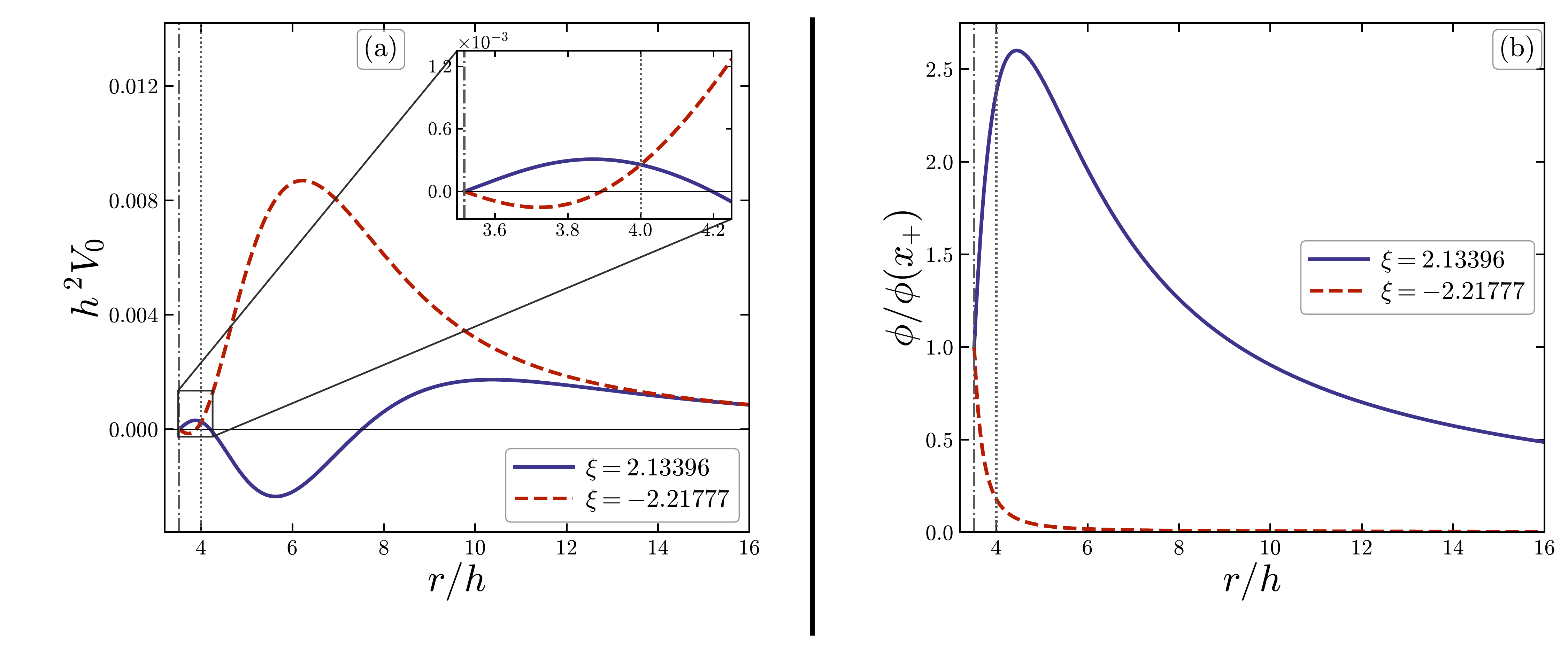}
\caption{(a) Effective potentials and (b) horizon-normalized static clouds at $a=0.388$ for the two critical couplings. The dot-dashed and dotted vertical lines mark the horizon and $r=4h$; the inset resolves the potential between these two radii, where the negative coupling produces its well.}
\label{fig:clouds}
\end{figure*}
Table~\ref{tab:critical} reports the calculated critical couplings. Figures~\ref{fig:thresholds} and \ref{fig:clouds} display the sampled onset curves and representative cloud profiles. For example, at $a=0.3$ the positive onset occurs at $\xi\simeq3.16678$ and negative coupling is stable. At $a=0.388$ the interval is approximately $[-2.21777,2.13396]$. The positive threshold is not monotone in $a$ over the sampled range: it decreases strongly from the Schwarzschild side and subsequently increases near extremality. The negative threshold is sensitive to the small positive-curvature region near $x_+$. Reducing the initial offset parameter from $10^{-7}$ to $10^{-8}$ and the relative tolerance from $2\times10^{-10}$ to $2\times10^{-11}$ reproduces the selected thresholds at $a=0.2,0.3,0.38,0.385,0.388,0.38838$ within $3\times10^{-8}$ in absolute coupling. Sampling the corresponding profiles shows no radial nodes for those tested roots. The large value at $a=0.1$ should be understood as a linear probe result, not evidence that such a coupling is natural in an effective field theory.

\begin{figure*}[t]
\centering
\safeincludegraphics[width=0.98\textwidth]{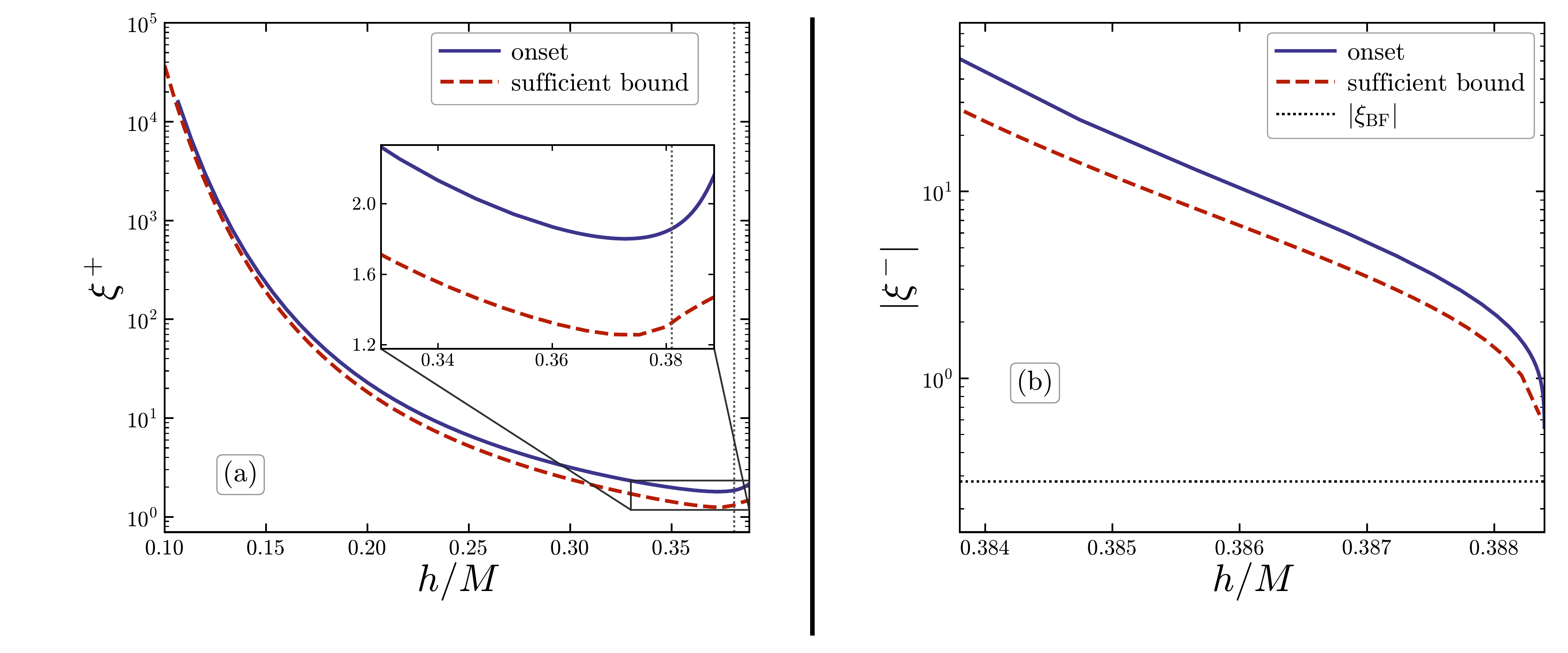}
\caption{Onset couplings and sufficient stability bounds from the integrated curvature weight. (a) Positive endpoint, with the range $h/M\geq0.33$ enlarged in the inset. (b) Magnitudes of the finite negative endpoints; the dotted line is the Breitenlohner--Freedman value. The sufficient interval lies inside the exact one.}
\label{fig:bounds}
\end{figure*}

We evaluate Eq.~\eqref{C} after interchanging the integration order, using
\begin{equation}
 C_\pm=\int_{x_+}^\infty\frac{\int_{x_+}^y x^2\RR_\pm(x)\dd x}{y^2 F(y)}\dd y.
\end{equation}
This removes the integrable logarithm at the simple horizon. Figure~\ref{fig:bounds} compares the resulting inner stability interval with the static onset values. At $a=0.388$, the sufficient interval is $[-1.47047,1.46454]$, compared with $[-2.21777,2.13396]$ from the zero-mode calculation. The bounds are conservative but remain quantitatively useful away from exact extremality. In evaluating $F$ close to a horizon, we avoid subtraction of nearly equal terms by expanding $p=x^2F$ about $x_+$ through cubic order, using $p''=2-w$ and $p^{(3)}=-w'$.


For $\ell>0$ and $m=0$ we match the horizon-regular solution to the decaying Schwarzschild Legendre function $Q_\ell(ax-1)$ in the region where the matter tail is negligible. For $m>0$ the outer behavior is $\phi\sim\exp(-mx)x^{-1-m/a}$; inward integration avoids the exponentially growing numerical component. The matching condition is equality of logarithmic derivatives, implemented as a normalized flux determinant. Table~\ref{tab:mass} gives representative first roots; varying the outer boundary from $x=70$ to $100$ changes the displayed values by less than their rounding precision. As anticipated from Eq.~\eqref{ordering}, both signs of coupling require a larger magnitude to destabilize higher multipoles or massive fields.
\begin{table}[t]
\centering
\caption{Selected critical couplings at $a=0.388$; $m=\mu h$.}
\label{tab:mass}
\begin{tabular}{cccc}
\hline\hline
$\bm{\ell}$ & $\bm{m}$ & $\bm{\xi_c^-}$ & $\bm{\xi_c^+}$\\
\hline
0 & 0 & $-$2.21777 & 2.13396\\
0 & 0.1 & $-$2.66288 & 3.73431\\
0 & 0.2 & $-$3.86565 & 6.64531\\
1 & 0 & $-$7.94510 & 8.58871\\
2 & 0 & $-$18.12653 & 19.18389\\
1 & 0.1 & $-$8.28759 & 9.61019\\
\hline\hline
\end{tabular}
\end{table}

\section{Tachyonic bound states}\label{sec:growth}
For $\omega=i\sigma$ the boundary conditions on $u$ are
\begin{equation}
 u\sim\ee^{\sigma r_*}\quad(r_*\to-\infty),\qquad u\to0\quad(r_*\to+\infty),
 \label{growthbc}
\end{equation}
where the latter behaves to leading exponential order as $\ee^{-\sqrt{\mu^2+\sigma^2}r_*}$. The radial eigenfunction is square integrable. With $s=h\sigma$, the dimensionless flux equations are
\begin{align}
 \phi_x&=\frac{j}{x^2F},\\
 j_x&=x^2\left[\frac{s^2}{F}+\frac{\ell(\ell+1)}{x^2}+m^2+\xi\RR\right]\phi.
 \label{growthode}
\end{align}
The horizon solution has $\phi\propto(x-x_+)^{s/F'(x_+)}$ at leading order. For the massless field, the outer condition is $\phi\propto x^{-1}\exp[-s x_*]$, where $\dd x_*/\dd x=1/F$. Its logarithmic derivative is $-s/F-1/x$ to leading order. We integrate inward from a large outer boundary and outward from the horizon, matching the two solutions at $x_m=x_++1$. The root condition is the vanishing of the flux Wronskian
\begin{equation}
 \mathcal W(s)=\phi_Lj_R-\phi_Rj_L=0.
 \label{wronskian}
\end{equation}
The overall normalization of the two solutions is irrelevant; in the calculation their two-component vectors are normalized before taking the determinant. The outer cutoff is $X=\max(x_++40,40/\max(s,0.01))$. The roots are checked against an independent discretization of the radial operator, as described below.

\begin{table}[t]
\centering
\caption{Representative unstable massless monopole modes. Growth rates $h\sigma$ from shooting and the finest finite-difference grid ($\Delta x_*=0.125$).}
\label{tab:growth}
\begin{tabular}{cccc}
\hline\hline
$\bm{a}$ & $\bm{\xi}$ & \textbf{Shooting} & \textbf{Finite difference}\\
\hline
0.300 & 4.0 & 0.00859015 & 0.00859019\\
0.380 & 2.5 & 0.01623415 & 0.01623420\\
0.385 & $-$25.0 & 0.00269072 & 0.00269076\\
0.388 & $-$3.0 & 0.00212094 & 0.00212094\\
0.388 & 3.0 & 0.02460136 & 0.02460147\\
\hline\hline
\end{tabular}
\end{table}

The values in Table~\ref{tab:growth} illustrate the two instability channels. In particular, at $a=0.388$ both coupling signs can produce growth, though at different couplings and rates. A negative patch of $V_\ell$ alone would not have established this conclusion; the variational criterion and the matched negative-energy solutions supply independent physical information. The instability represents growth of the linear scalar on the specified exterior. It should not be confused with superradiance, which requires an energy-extraction mechanism absent in this static, neutral problem.

As an independent check of the spectrum, we discretize $-\dd^2/\dd x_*^2+h^2V_0$ on a uniform tortoise grid with Dirichlet endpoints at $x_*=\pm14/s_{\rm shoot}$, where $x_*=0$ at $x=x_++1$. The inverse map is constructed by integrating $\dd x/\dd x_*=F$ outward and $\dd\ln(x-x_+)/\dd x_*=F/(x-x_+)$ toward the horizon. This avoids loss of radial resolution there. The diagonal and off-diagonal entries of the symmetric tridiagonal matrix are $2/\Delta^2+h^2V_0$ and $-1/\Delta^2$, respectively, where $\Delta$ is the grid spacing. Its lowest eigenvalue yields $s=\sqrt{-E_0}$. The computed values at $\Delta=0.5,0.25,0.125$ show the expected second-order convergence; moving the endpoints to $\pm20/s_{\rm shoot}$ at $\Delta=0.25$ changes $s$ by less than $10^{-9}$ for the tested cases. The maximum difference between the finest grid and shooting is $1.1\times10^{-7}$, and the largest relative difference is below $2\times10^{-5}$. In the shooting calculation, moving the matching point to $x_++0.5$ or $x_++2$ changes the five roots by less than $2\times10^{-12}$. Reducing the horizon offset and relative tolerance by a factor of ten and increasing the outer cutoff coefficient from 40 to 60 changes the growth rates by at most $2.3\times10^{-8}$. These differences give numerical error estimates for the reported examples, rather than certified interval enclosures. These comparisons check both the sign and magnitude of the fundamental negative eigenvalues. They do not constitute a precision certification of all higher eigenvalues.

\begin{figure*}[t]
\centering
\safeincludegraphics[width=0.98\textwidth]{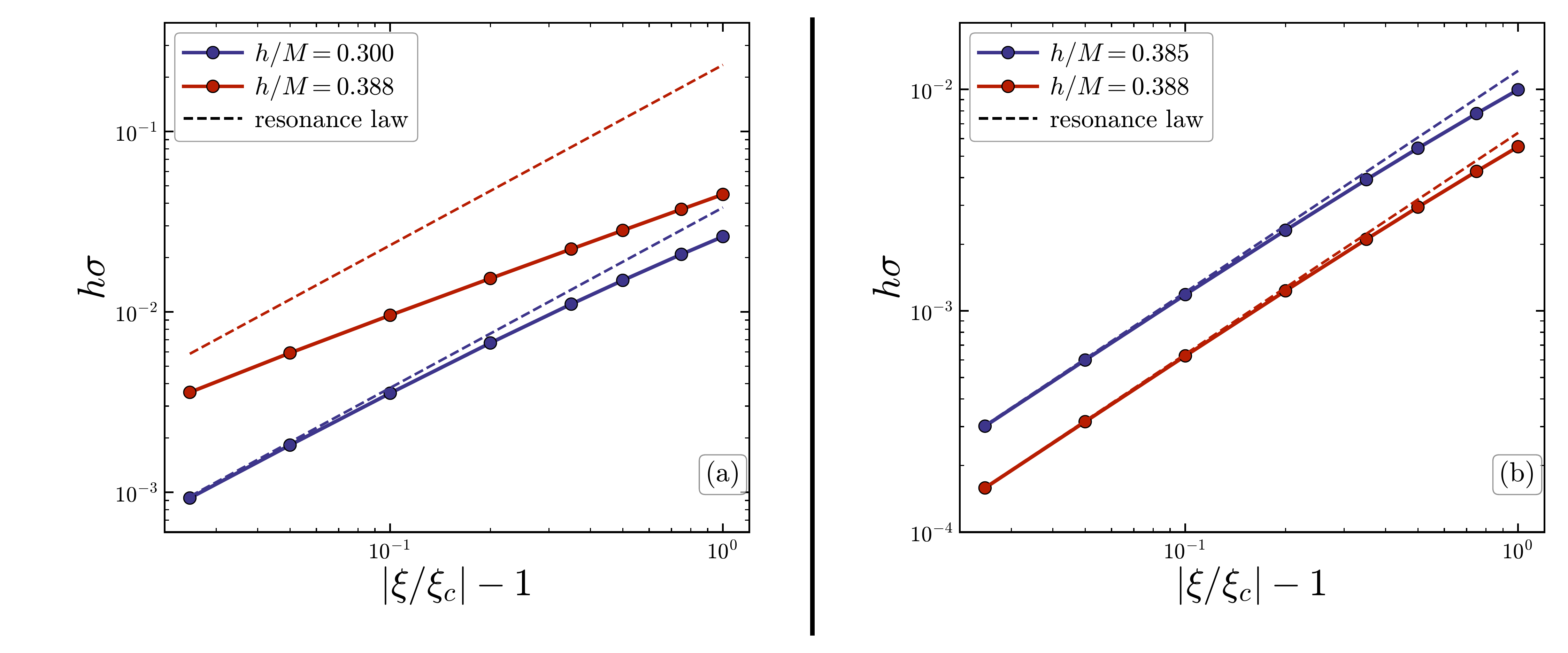}
\caption{Growth rates against the fractional distance from onset. (a) Positive-coupling branch. (b) Negative-coupling branch. Symbols are eigenvalue computations and dashed lines the resonance law of Eq.~\eqref{growthlaw} with the slopes quoted in the text.}
\label{fig:growth}
\end{figure*}

For the massless monopole, let $u_0=x\phi_c$ denote the zero-energy resonance at $\xi_c$, normalized by $\phi_c(x_+)=1$. Its asymptotic constants are $U_H=x_+$ and $U_\infty=-j_\infty$. Write $u_s$ for the nearby decaying eigenfunction, normalized so that it tends to $u_0$ on compact subsets as $s\to0^+$. Subtraction of the radial equations and integration over the tortoise line give
\begin{equation}
 s^2\int u_0u_s\dd x_*=-\Delta\xi\int F\RR\,u_0u_s\dd x_*.
\end{equation}
The left-hand integral has leading behavior $(U_H^2+U_\infty^2)/s$ because the resonance tends to constants and the bound state decays on length $s^{-1}$ at both ends. The curvature integral is localized and tends to $B[\phi_c]$ of Eq.~\eqref{AB}. Hence
\begin{equation}
 s=-\frac{B[\phi_c]}{U_H^2+U_\infty^2}\Delta\xi+o(|\Delta\xi|).
 \label{growthlaw}
\end{equation}
This is the linear binding law at a one-dimensional zero-energy resonance, consistent with weak-binding spectral theory \cite{Simon1976,Simon1977}. It is not the square-root dependence that would follow from ordinary isolated-eigenvalue perturbation theory. For $d=|\xi/\xi_c|-1>0$, write $s=\gamma d+o(d)$. The four pairs $(a,\operatorname{sgn}\xi_c)=(0.3,+),(0.388,+),(0.385,-),(0.388,-)$ give $\gamma=0.037871,0.234009,0.012145,0.006370$, respectively. Figure~\ref{fig:growth} compares the slope predictions with matched solutions. The particularly narrow linear regime of the positive branch at $a=0.388$ cautions against applying the simple-horizon expansion uniformly in the extremal limit.

\begin{figure*}[t]
\centering
\safeincludegraphics[width=0.98\textwidth]{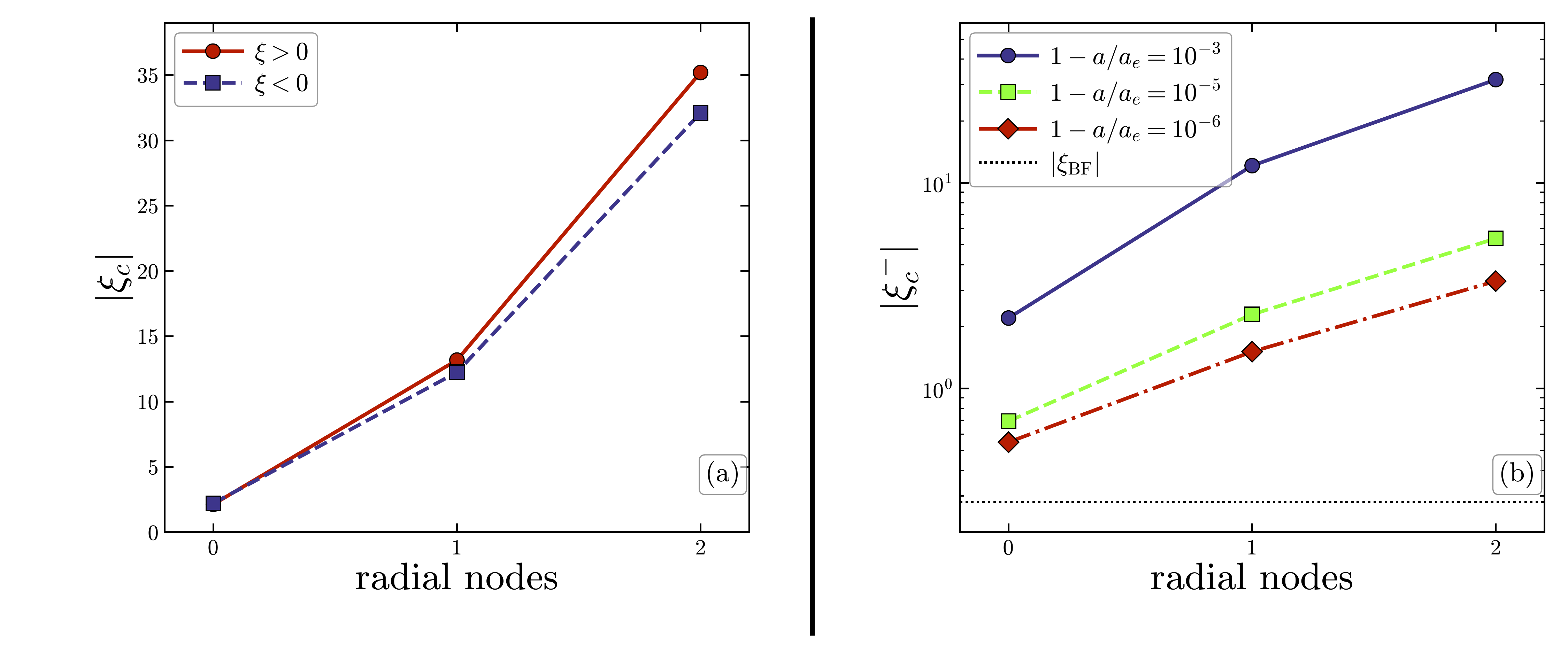}
\caption{First three zero-frequency resonances indexed by the number of radial nodes. (a) Both signs of coupling at $a=0.388$. (b) Negative branch at three distances from extremality; the dotted line is the Breitenlohner--Freedman value.}
\label{fig:excited}
\end{figure*}

The first zero-frequency solution is nodeless, while subsequent roots have radial nodes. The oscillation theorem for the one-dimensional radial problem relates the number of nodes of the left-regular zero-energy solution to the number of negative eigenvalues (at a threshold the zero resonance is not counted). A negative direction cannot disappear as the magnitude of the coupling increases along either ray: if $A+\xi B<0$, the curvature term has the destabilizing sign and increasing $|\xi|$ makes the form more negative on the same subspace. Thus successive resonances mark the entry of additional unstable modes. At $a=0.388$, the first three positive roots are $2.13396,13.17750,35.19771$ and the negative roots are $-2.21777,-12.24614,-32.10359$. Their sampled radial profiles have zero, one and two nodes, respectively. On the negative branch at $a=a_e(1-10^{-6})$, these first three magnitudes decrease to $0.54792,1.51038,3.32800$. Figure~\ref{fig:excited} displays these results. This finite set of roots does not exhaust the spectrum. The analytic extremal argument in the following section determines when infinitely many negative modes must occur.

\section{Extremal throat and the Breitenlohner--Freedman bound}\label{sec:extremal}
At $a=a_e$ a double root appears. From Eq.~\eqref{dimless},
\begin{equation}
 F''(x_e)=\frac{x_e-2}{x_e^2},\qquad L_2^2=\frac{2h_e^2x_e^2}{x_e-2}.
 \label{L2}
\end{equation}
In the scaling $r=r_e+\varepsilon y$, $t=\tau/\varepsilon$, the leading metric is
\begin{equation}
 \dd s^2=-\frac{y^2}{L_2^2}\dd\tau^2+\frac{L_2^2}{y^2}\dd y^2+r_e^2\dd\Omega^2,
 \label{throat}
\end{equation}
which is $\mathrm{AdS}_2\times S^2$ in Poincar\'e coordinates \cite{Kunduri2013}. Its scalar curvature is consistent with $R_e=2/r_e^2-2/L_2^2=(4-x_e)/(h_e^2x_e^2)>0$. The angular reduction of Eq.~\eqref{kg} gives an $\mathrm{AdS}_2$ scalar with effective squared mass
\begin{equation}
 \mu_{\rm eff}^2=\mu^2+\frac{\ell(\ell+1)}{r_e^2}+\xi R_e.
\end{equation}
The $\mathrm{AdS}_2$ BF bound \cite{BF1982a,BF1982b,Durkee2011} is
\begin{equation}
 c_\ell=L_2^2\mu_{\rm eff}^2\geq-\frac14.
 \label{bf}
\end{equation}
Since $R_e>0$, saturation gives the explicit negative coupling
\begin{equation}
\xi_{\rm BF}(\ell,m)= -\frac{(x_e-2)/8+\ell(\ell+1)+m^2x_e^2}{4-x_e}.
 \label{xibf}
\end{equation}
For the massless monopole, $L_2^2/h_e^2=16.54914323$ and $\xi_{\rm BF}=-0.2806033505$. Positive coupling cannot violate the throat BF bound, even though it can generate the exterior instability described above. This is a particularly simple illustration of why near-horizon and global criteria must be distinguished.

For the present test-field equation one can establish more than a local throat criterion. As $r_*\to-\infty$ at extremality,
\begin{equation}
 r_*\sim-\frac{L_2^2}{r-r_e},\qquad V_\ell=\frac{c_\ell+o(1)}{r_*^2}.
 \label{inverse}
\end{equation}
Suppose $c_\ell<-1/4$. Set $z=-r_*$ and use a compactly supported trial function $u(z)=\sqrt{z}\,w(\ln z)$ far down the throat. Integration by parts gives
\begin{equation}
 Q[u]=\int\left[|w'|^2+(c_\ell+1/4+o(1))|w|^2\right]\dd\ln z.
 \label{logform}
\end{equation}
The inverse-square threshold is the familiar critical coefficient of the one-dimensional Hardy form \cite{Case1950,ReedSimon1978}. Choose $w$ supported on a logarithmic interval of length $D>\pi/\sqrt{-c_\ell-1/4}$, for instance a smooth approximation to a sine with Dirichlet endpoints. Translating this interval sufficiently far toward the horizon makes its form negative. Arbitrarily many disjoint translated intervals then provide negative trial subspaces of arbitrary finite dimension. Since the essential spectrum begins at zero, the min--max principle implies infinitely many negative eigenvalues accumulating at zero. Thus strict violation of Eq.~\eqref{bf} is sufficient for a global exponential mode instability at exact extremality in this model. This argument alone does not establish the converse. For the present metric, a separate global estimate settles the negative-coupling endpoint, including equality.

The BF condition is often only a local test. Here the exact metric allows a direct proof of global positivity at its negative-coupling saturation value. Write $p=x^2F$, $w=x^2\RR$, and set $z=x-x_e$ at extremality. Then
\begin{equation}
 p(x_e)=p'(x_e)=0,\qquad p''=2-w,\qquad w_e=4-x_e.
 \label{pidentity}
\end{equation}
Choose the positive comparison function $g=z^{-1/2}$. The ground-state transformation, obtained by substituting $\phi=gv$ and integrating by parts, gives
\begin{align}
 Q_\xi[gv]&=\int_{x_e}^\infty\left[p g^2|v'|^2+D_\xi g^2|v|^2\right]\dd x,\\
 D_\xi&=\frac{p'}{2z}-\frac{3p}{4z^2}+\ell(\ell+1)+m^2x^2+\xi w.
 \label{groundext}
\end{align}
All trial functions have compact support away from the endpoints; no singular boundary condition on the physical scalar is imposed by the choice of $g$. Using Eq.~\eqref{pidentity}, the derivative terms can be written as
\begin{equation}
 D_0^{(p)}=\frac14\int_0^1(3t-1)p''(x_e+tz)\dd t.
 \label{kernel}
\end{equation}
On $x_e\leq x\leq4$, $w$ decreases and $p''$ increases. Splitting the integral at $t=1/3$ consequently gives $D_0^{(p)}\geq p''(x_e)/8=(x_e-2)/8$. Since $0\leq w\leq w_e$ there, substitution of Eq.~\eqref{xibf} in Eq.~\eqref{groundext} yields $D_{\xi_{\rm BF}}\geq0$, including the angular and mass terms: $\ell(\ell+1)+m^2x^2\geq\ell(\ell+1)+m^2x_e^2$.

For $x\geq4$ the sign of $w$ is reversed. On the full extremal exterior one has
\begin{equation}
 b\leq p''\leq B,\quad b=x_e-2,\quad B=2+32\ee^{-5}/a_e.
\end{equation}
The upper bound follows from $x^2(x-4)\ee^{-x}\leq32\ee^{-5}$ for $x\geq4$, by maximizing the two factors $x^2\ee^{-x/2}$ and $(x-4)\ee^{-x/2}$ separately. Thus Eq.~\eqref{kernel} gives $D_0^{(p)}\geq(4b-B)/24>0$. The curvature, mass and angular contributions are all nonnegative in this region at $\xi_{\rm BF}$. This proves $Q_{\xi_{\rm BF}}\geq0$ everywhere. Since $Q_0\geq0$ and the forms are affine in $\xi$, all intermediate negative couplings are stable. Combined with the inverse-square instability proof, this establishes, for every $\ell$ and $m\geq0$ at exact extremality,
\begin{equation}
\xi_c^-(a_e;\ell,m)=\xi_{\rm BF}(\ell,m).
 \label{exactBF}
\end{equation}
The equality is a property of this background and should not be inferred for arbitrary $\mathrm{AdS}_2$ throats.

For the massless monopole the convergence of the nonextremal negative endpoint can also be proved. Put $\eta=1-a/a_e$ and multiply its form by $a/a_e$. Its kinetic coefficient is then $p_e-\eta x^2$, and the curvature weight is exactly $w_e(x)$ (here the subscript denotes the extremal function). With the same comparison function $g=(x-x_e)^{-1/2}$, the change in the residual of Eq.~\eqref{groundext} is
\begin{equation}
 \Delta D=\eta\frac{x(3x_e-x)}{4(x-x_e)^2}.
\end{equation}
It is nonnegative up to $3x_e$. Beyond that radius it is bounded below by $-\eta/4$, whereas the extremal residual is bounded below by $(4b-B)/24$. For $a_4<a<a_e$ the latter bound exceeds $(1-a_4/a_e)/4$. Thus $\xi_{\rm BF}(0,0)$ lies inside the nonextremal stability interval. For each fixed $\xi<\xi_{\rm BF}$, a compactly supported negative trial function in the extremal geometry remains negative for sufficiently small $\eta$. Together these statements imply
\begin{equation}
 \lim_{a\uparrow a_e}\xi_c^-(a;0,0)=\xi_{\rm BF}(0,0).
 \label{limitBF}
\end{equation}
The slow approach apparent in Fig.~\ref{fig:thresholds} therefore does not indicate a distinct limiting endpoint. No rate of convergence is asserted by this proof.

\begin{figure*}[t]
\centering
\safeincludegraphics[width=0.72\textwidth]{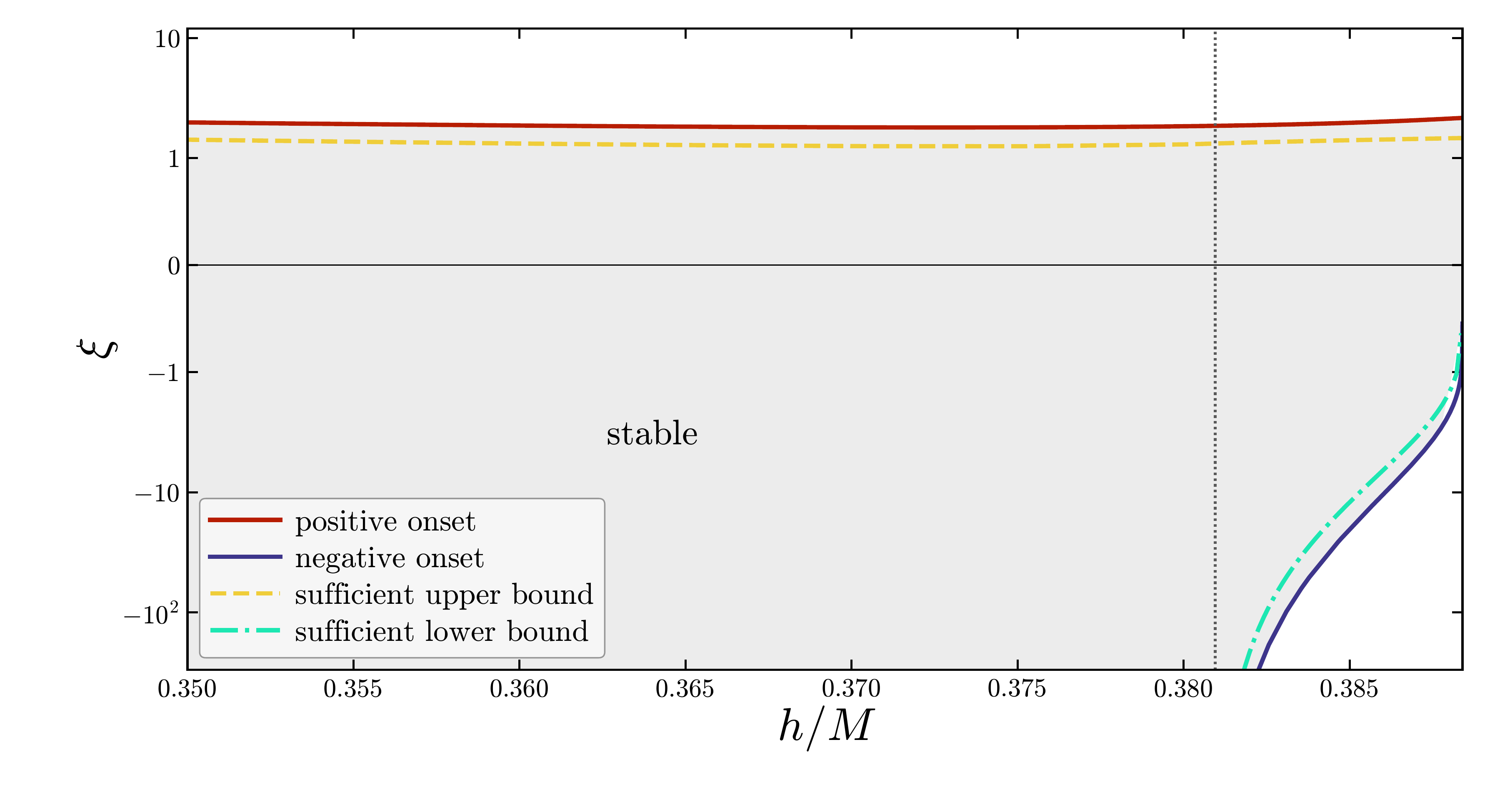}
\caption{Stability interval (shaded) between the positive and negative onset curves, from $h/M=0.35$ to extremality. The negative onset exists only to the right of $a_4$ (dotted vertical line). Dashed and dot-dashed curves are the sufficient bounds, which enclose a subset of the interval.}
\label{fig:phase}
\end{figure*}

For positive coupling the regular zero-frequency solution at extremality has the Frobenius behavior $\phi\propto z^{q_+}$, where $q_+=-1/2+\sqrt{1/4+c_0}$. We integrate from $z=\epsilon$ with $\phi=1$ and $p\phi'/\phi=pq_+/\epsilon$, and remove the constant at infinity as in Eq.~\eqref{tail}. For $\ell=m=0$ the first nodeless root is $\xi_c^+(a_e)\simeq2.16269$. Varying $\epsilon$ from $10^{-5}$ to $10^{-8}$ changes this root by less than $10^{-8}$ in the numerical calculation. The resulting stability interval is therefore approximately $[-0.28060335,2.16269]$, with the negative endpoint exact in the sense of Eq.~\eqref{exactBF} and the positive endpoint numerical. The near-extremal positive entries in Table~\ref{tab:critical} are consistent with this value. Figure~\ref{fig:phase} summarizes the sampled stability interval and the sufficient bounds. This does not exclude the polynomial horizon derivative instability of Refs.~\cite{Aretakis2011,Aretakis2015,Lucietti2012,Lucietti2013,Gralla2018}, which is distinct from exponential mode growth.

\section{Astrophysical scales and observational bounds}\label{sec:astro}
The results so far are dimensionless. To connect them with data we restore units. The halo scale is $h=a\,GM/c^2$ and the growth rate is $\sigma=sc/h$, so the e-folding time of an unstable mode is
\begin{equation}
 \tau=\frac{1}{\sigma}=\frac{a}{s}\,\frac{GM}{c^3},\qquad \frac{GM_\odot}{c^3}=4.93\,\mu{\rm s}.
 \label{tau}
\end{equation}
A scalar of dimensionless mass $m=\mu h$ corresponds to a particle of rest energy
\begin{equation}
 m_\Phi c^2=\frac{m}{a}\,\frac{\hbar c^3}{GM}=1.34\times10^{-10}\,{\rm eV}\;\frac{m}{a}\,\frac{M_\odot}{M}.
 \label{mphi}
\end{equation}
Table~\ref{tab:times} lists $\tau$ for the five modes of Table~\ref{tab:growth} and for three masses: a $10M_\odot$ object, Sgr~A$^*$ with $M=4.297\times10^6M_\odot$ and M87$^*$ with $M=6.5\times10^9M_\odot$, the mass values adopted in Ref.~\cite{Errehymy2026}. The times range from a millisecond for stellar masses to between six minutes and one hour for Sgr~A$^*$ and between six days and two months for M87$^*$. All of them are far below any accretion or evolutionary time. A coupling outside the stability interval therefore cannot coexist with a long-lived Einasto-supported black hole in its unscalarized state: either such couplings are excluded for an object of this kind, or the object settles into a different configuration. For neutron stars the corresponding end state is known to depend on terms in the coupling function beyond the quadratic one, and ranges from a scalarized star to gravitational collapse \cite{Mendes2016}. According to Eq.~\eqref{mphi}, the massive thresholds of Table~\ref{tab:mass} with $m=0.1$ at $a=0.388$ refer to $m_\Phi c^2\simeq3.4\times10^{-12}$~eV for $10M_\odot$, $8.0\times10^{-18}$~eV for Sgr~A$^*$ and $5.3\times10^{-21}$~eV for M87$^*$, which is the ultralight range.

\begin{table*}[t]
\centering
\caption{E-folding times of the unstable massless monopole modes of Table~\ref{tab:growth}, from Eq.~\eqref{tau}, for three masses.}
\label{tab:times}
\begin{tabular}{ccccccc}
\hline\hline
$\bm{a}$ & $\bm{\xi}$ & $\bm{h\sigma}$ & $\bm{\tau c^3/GM}$ & $\bm{\tau}$ \textbf{(}$\bm{10M_\odot}$\textbf{) [ms]} & $\bm{\tau}$ \textbf{(Sgr A}$\bm{^*}$\textbf{) [min]} & $\bm{\tau}$ \textbf{(M87}$\bm{^*}$\textbf{) [d]}\\
\hline
0.300 & 4.0 & 0.00859 & 34.9 & 1.72 & 12.3 & 12.9\\
0.380 & 2.5 & 0.01623 & 23.4 & 1.15 & 8.26 & 8.67\\
0.385 & $-25.0$ & 0.00269 & 143.1 & 7.05 & 50.5 & 53.0\\
0.388 & $-3.0$ & 0.00212 & 182.9 & 9.01 & 64.5 & 67.8\\
0.388 & 3.0 & 0.02460 & 15.8 & 0.777 & 5.56 & 5.84\\
\hline\hline
\end{tabular}
\end{table*}

\begin{figure*}[t]
\centering
\safeincludegraphics[width=0.98\textwidth]{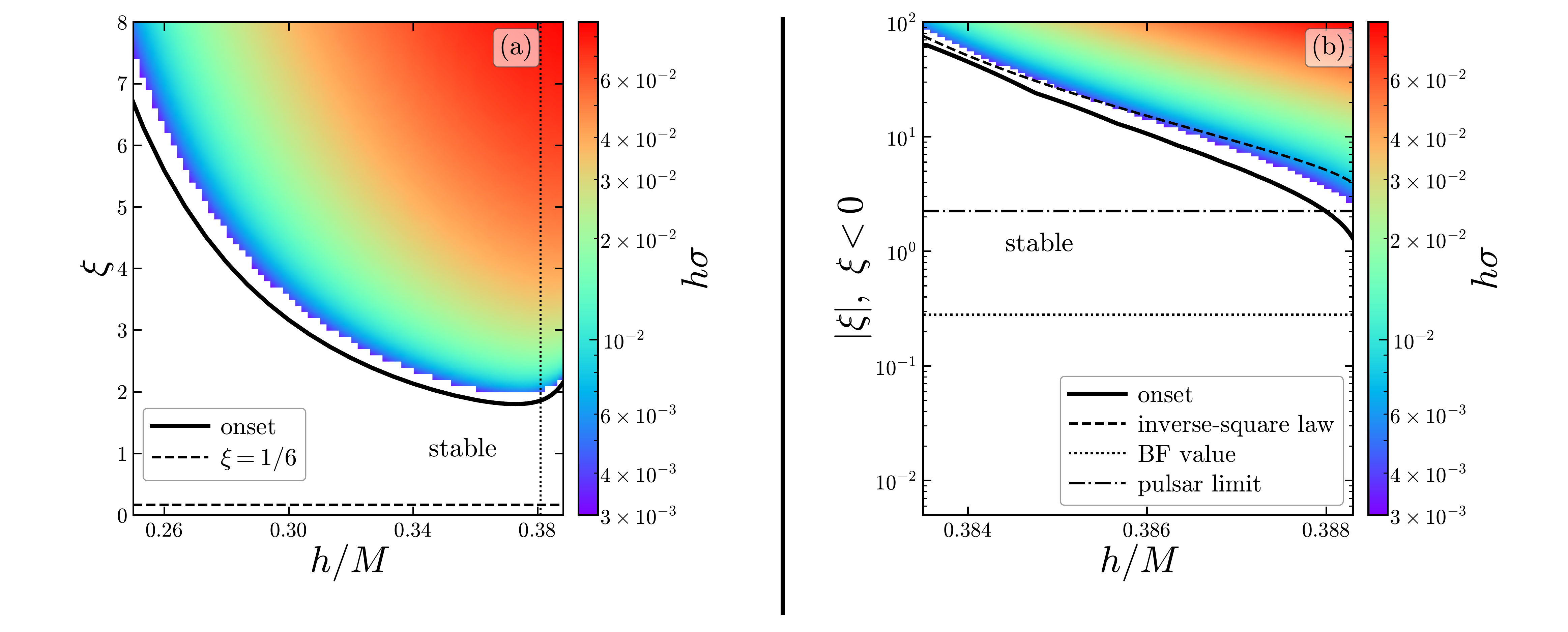}
\caption{Growth rate $h\sigma$ of the fundamental massless monopole mode over the plane of halo scale and coupling, from the lowest eigenvalue of the discretized radial operator. (a) Positive coupling; the dotted vertical line is $a_4$ and the dashed horizontal line the conformal value. (b) Negative coupling on a logarithmic axis for $a>a_4$; the dashed black curve is the inverse-square law of Eq.~\eqref{scaling}, the dotted line the Breitenlohner--Freedman value and the dot-dashed line the coupling excluded by pulsar timing under the identification $\xi=\beta_0/2$. Solid black curves are the onset couplings; the white region is stable or has $h\sigma<3\times10^{-3}$.}
\label{fig:map}
\end{figure*}

Figure~\ref{fig:map} extends the isolated examples to the whole parameter plane. The lowest eigenvalue of the tridiagonal operator of Sec.~\ref{sec:growth} was computed on a grid of $70\times81$ points for positive coupling and $60\times81$ points for negative coupling, with $\Delta x_*=0.5$ and endpoints at $x_*=\pm7000$; this solver reproduces the five shooting values of Table~\ref{tab:growth} to within $1.5\times10^{-7}$ at $\Delta x_*=0.125$. The solid onset curves are computed with the shooting method of Sec.~\ref{sec:clouds} on the same values of $a$ and reproduce the entries of Table~\ref{tab:critical} to all displayed digits. On the positive side the growth rate increases monotonically with $\xi$ and, at fixed $\xi$, with $a$ up to the neighborhood of $a_4$; the largest value on the map is $h\sigma=0.086$ at $\xi=8$. On the negative side the unstable region is a wedge whose lower edge falls from $|\xi_c^-|=65.4$ at $a=0.3835$ to $0.28$ at $a_e$, following the inverse-square law at its left end and bending toward $|\xi_{\rm BF}|$ at its right end.

\begin{figure*}[t]
\centering
\safeincludegraphics[width=0.98\textwidth]{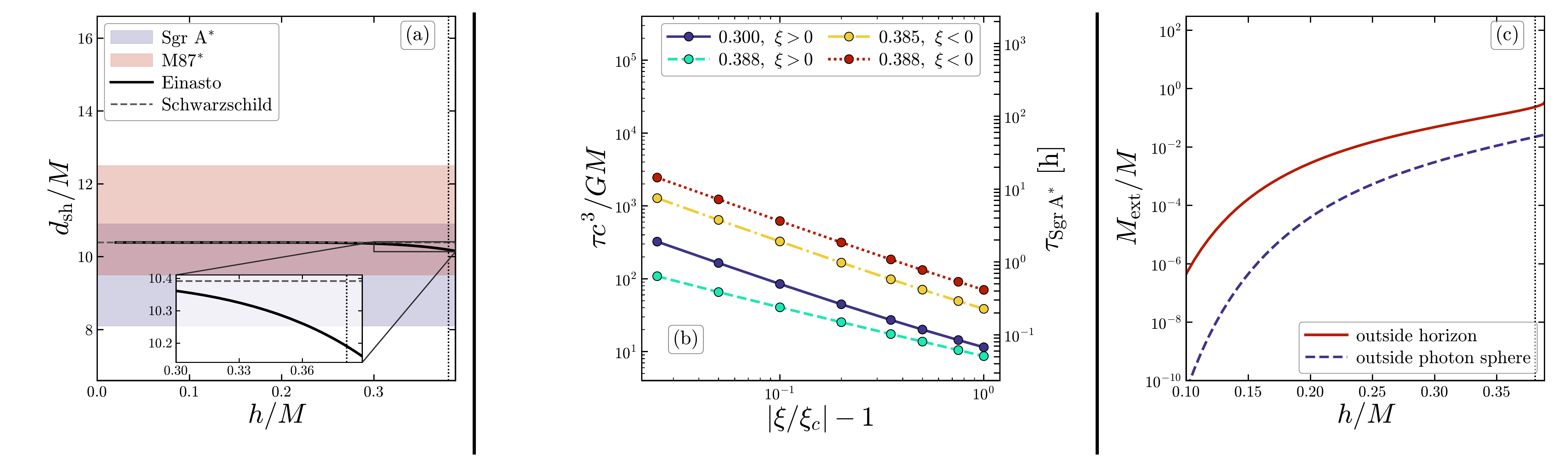}
\caption{Physical scales of the Einasto-supported black hole. (a) Diameter of the critical curve in units of the total mass against the halo scale, with the EHT $1\sigma$ intervals for Sgr~A$^*$ and M87$^*$ taken from Ref.~\cite{Errehymy2026}; the inset enlarges the region $a\geq0.3$ and the dotted vertical line marks $a_4$. (b) E-folding time of the fundamental mode in units of $GM/c^3$ against the fractional distance from onset on four branches; the right-hand axis gives hours for Sgr~A$^*$. (c) Fraction of the total mass outside the event horizon and outside the photon sphere.}
\label{fig:obs}
\end{figure*}

The geometry itself can be compared with horizon-scale imaging. The photon sphere solves $rf'(r)=2f(r)$ and the diameter of the critical curve seen from infinity is
\begin{equation}
 d_{\rm sh}=\frac{2r_{\rm ph}}{\sqrt{f(r_{\rm ph})}}.
 \label{dsh}
\end{equation}
For the Schwarzschild geometry $d_{\rm sh}=2\sqrt{27}M=10.39M$. Along the Einasto black-hole branch we find $d_{\rm sh}/M=10.36$ at $a=0.3$, $10.19$ at $a_4$ and $10.16$ at $a_e$, where $r_{\rm ph}=2.78M$. The EHT diameters quoted in Ref.~\cite{Errehymy2026}, $d_{\rm sh}=(9.5\pm1.4)M$ for Sgr~A$^*$ and $(11.0\pm1.5)M$ for M87$^*$, contain this entire range [Fig.~\ref{fig:obs}(a)]: the largest departure from the Schwarzschild value, $0.23M$, is about one sixth of the quoted uncertainty. The reason is visible in Fig.~\ref{fig:obs}(c). Although up to one third of the mass lies outside the horizon near extremality, the mass outside the photon sphere never exceeds $0.026M$, so light rays that define the shadow see nearly the full mass. Present images therefore do not bound $h/M$ on the black-hole branch, and a sixfold gain in the precision of the diameter is needed before the interval $a_4<a<a_e$, where both instability channels are open, can be separated from the Schwarzschild limit. This differs from extended Einasto halos, for which the same data limit the central density \cite{Errehymy2026}. Stellar orbits do not help either. The astrometry of S2 limits any extended mass inside its orbit to about $1200M_\odot$ \cite{GRAVITY2024}, but the matter considered here sits within a few gravitational radii, far inside the pericenter of S2, and is counted as part of $M$. This is also why $M$ in Eq.~\eqref{dsh} is the mass that stellar dynamics measures.

\begin{figure*}[t]
\centering
\safeincludegraphics[width=0.98\textwidth]{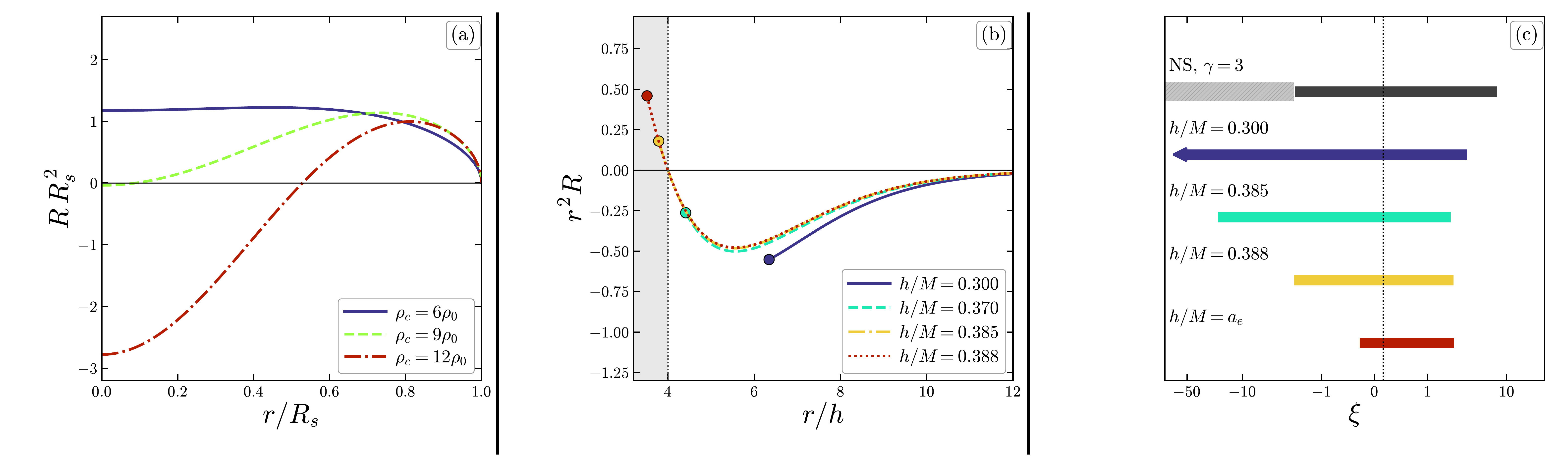}
\caption{Neutron star and Einasto-supported black hole as two realizations of a sign-changing curvature. (a) Ricci scalar $R=8\pi(\epsilon-3p)$ inside $\gamma=3$ polytropic stars of three central densities; it turns negative in the core once the compactness exceeds $0.27$. (b) Curvature weight $r^2R$ outside the horizon (circles) for four halo scales; the shaded band is the region $r<4h$ of positive curvature. (c) Intervals of stable coupling: the polytropic star under $\xi=\beta_0/2$, with the pulsar-timing exclusion hatched, and the black hole at four halo scales; the arrow marks an interval unbounded below and the dotted line the conformal value.}
\label{fig:analogue}
\end{figure*}

The coupling can be compared with measured bounds through the neutron-star problem. In scalar-tensor gravity a perturbation $\delta\varphi$ of the scalar about a general-relativistic star obeys \cite{Mendes2016}
\begin{equation}
 \Box\,\delta\varphi=-4\pi\beta_0T\,\delta\varphi,
 \label{stt}
\end{equation}
where $T$ is the trace of the matter stress tensor and $\beta_0$ the quadratic coefficient of the coupling function. With $R=-8\pi T$, Eq.~\eqref{kg} for $\mu=0$ has the same form, and the two problems are identified by
\begin{equation}
 \xi=\frac{\beta_0}{2}.
 \label{map}
\end{equation}
This is the relation obtained in Ref.~\cite{Mendes2016} for a field with a $\xi R\Phi^2$ term. In a star, $T=3p-\epsilon$ is negative in the envelope and, above a compactness $\mathcal C=0.262^{+0.011}_{-0.017}$ that is nearly independent of the equation of state, positive in the core \cite{Podkowka2018}. In the Einasto halo Eq.~\eqref{pressure} gives
\begin{equation}
 T=\left(\frac{r}{h}-4\right)\rho,
 \label{trace}
\end{equation}
negative inside $r=4h$ and positive outside. Figure~\ref{fig:analogue} shows the two cases side by side. For the $\gamma=3$ polytrope of Ref.~\cite{Mendes2016} we integrated the Tolman--Oppenheimer--Volkoff equations and recover its maximum mass, $2.03M_\odot$ at compactness $0.316$, and the onset of a positive central trace at $\rho_c=8.94\rho_0$, where $\mathcal C=0.270$. The star always offers the $T<0$ channel and acquires the $T>0$ channel only when it is compact enough. The black hole always offers the $T>0$ channel, because the outer region is always exposed, and acquires the $T<0$ channel only when $h/M>a_4$. The halo scale relative to the horizon plays the role that compactness plays for the star, with the order of the two regions reversed.

Under Eq.~\eqref{map} the numbers are of the same order. Spontaneous scalarization of the polytropic star sets in at $\beta_0\simeq-4.35$, that is $\xi\simeq-2.2$, and its positive channel requires $\beta_0\gtrsim15$, that is $\xi\gtrsim7.5$ \cite{Mendes2016}. The Einasto black hole has $\xi_c^-=-2.22$ at $a=0.388$ and a positive threshold between $1.80$ and $3.17$ for $0.3\leq a<a_e$ (Table~\ref{tab:critical}). Pulsar timing excludes $\beta_0\lesssim-4.5$ \cite{Mendes2016}, and the analysis of seven binary pulsars closes the remaining scalarization window for the class of theories considered there \cite{Zhao2022}. If the scalar studied here is such a universally coupled field, then $\xi\lesssim-2.25$ is ruled out independently of black holes. Reading the onset curve of Fig.~\ref{fig:map}(b) at $|\xi_c^-|=2.25$ gives $a=0.3880$: the negative channel can then operate only for $0.3880<a<a_e$, a band of width $\Delta a\simeq4\times10^{-4}$ in which $|\xi_c^-|$ falls from $2.25$ to the Breitenlohner--Freedman value $0.28$. The positive channel is not touched by these limits, and its threshold is about four times lower than that of the polytropic star, so that a compact object of this type would probe smaller positive couplings than neutron stars do. The identification holds at the level of linear perturbations on a fixed background; it does not extend to fields that do not couple universally to matter, for which the pulsar limits do not apply.

Laboratory data bound the coupling only weakly. The Higgs boson is the one scalar known to exist, and collider measurements give $|\xi|<2.6\times10^{15}$ for its coupling to curvature \cite{Atkins2013}. Every threshold in Table~\ref{tab:critical}, including $\xi_c^+\simeq4.4\times10^4$ at $a=0.1$, lies below this bound. By Eq.~\eqref{mphi}, however, a field as heavy as the Higgs has $m\sim1$ only for $M\sim10^{-21}M_\odot$, and for astrophysical masses its mass term stabilizes every mode through the ordering of Eq.~\eqref{ordering}. The instability studied here is therefore relevant to light scalars around stellar-mass and supermassive objects, where the pulsar-timing limits on the coupling are the operative ones.

\begin{figure*}[t]
\centering
\safeincludegraphics[width=0.98\textwidth]{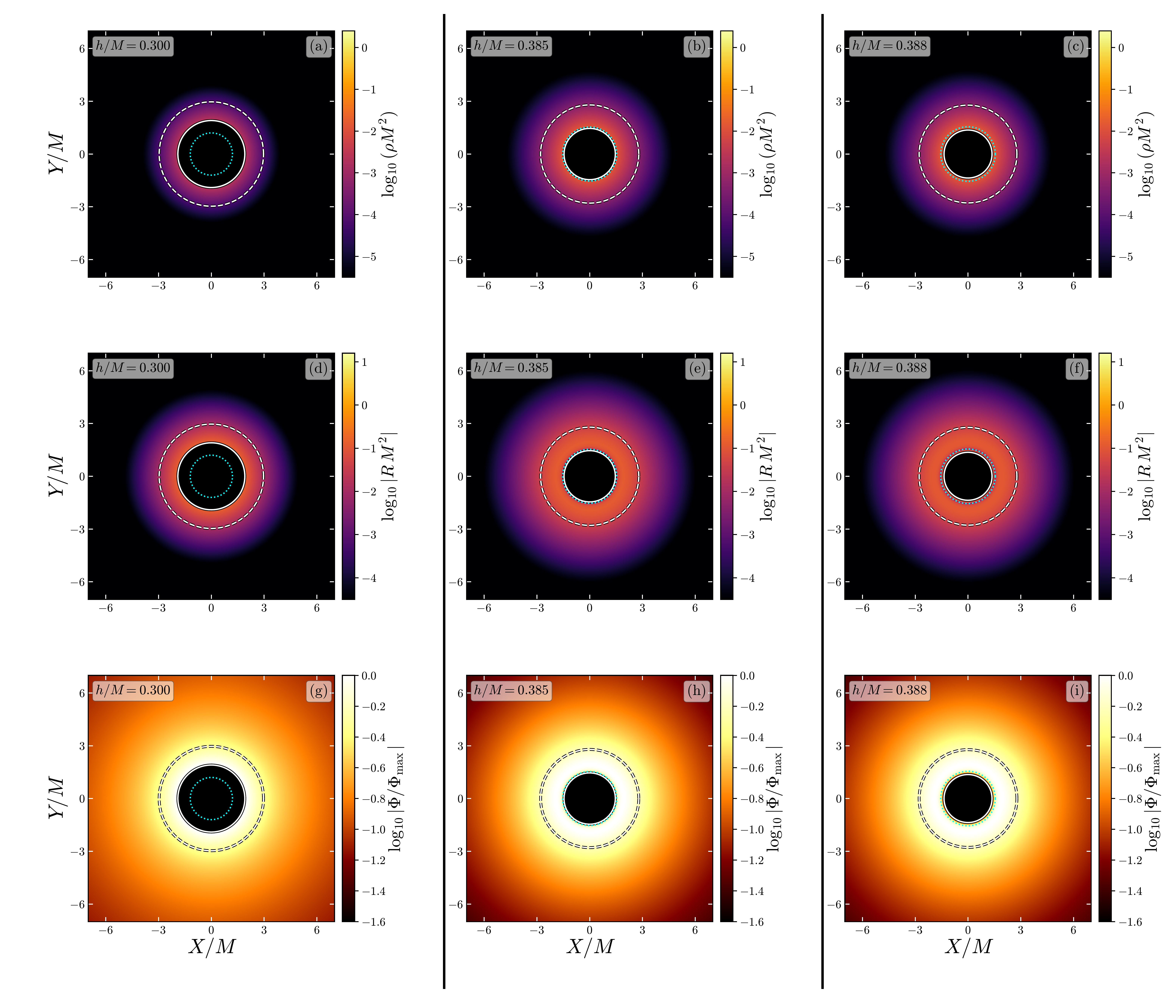}
\caption{Equatorial maps of the Einasto-supported black hole for $h/M=0.300$, $0.385$ and $0.388$ (columns). (a)--(c) Halo density. (d)--(f) Magnitude of the Ricci scalar. (g)--(i) Growing monopole mode for $\xi=4$, normalized to its maximum. The black disk is the interior of the event horizon (solid circle), the dashed circle is the photon sphere and the dotted circle is $r=4h$, where the curvature changes sign; in the left column it lies behind the horizon.}
\label{fig:halomaps}
\end{figure*}

\begin{figure*}[t]
\centering
\safeincludegraphics[width=0.98\textwidth]{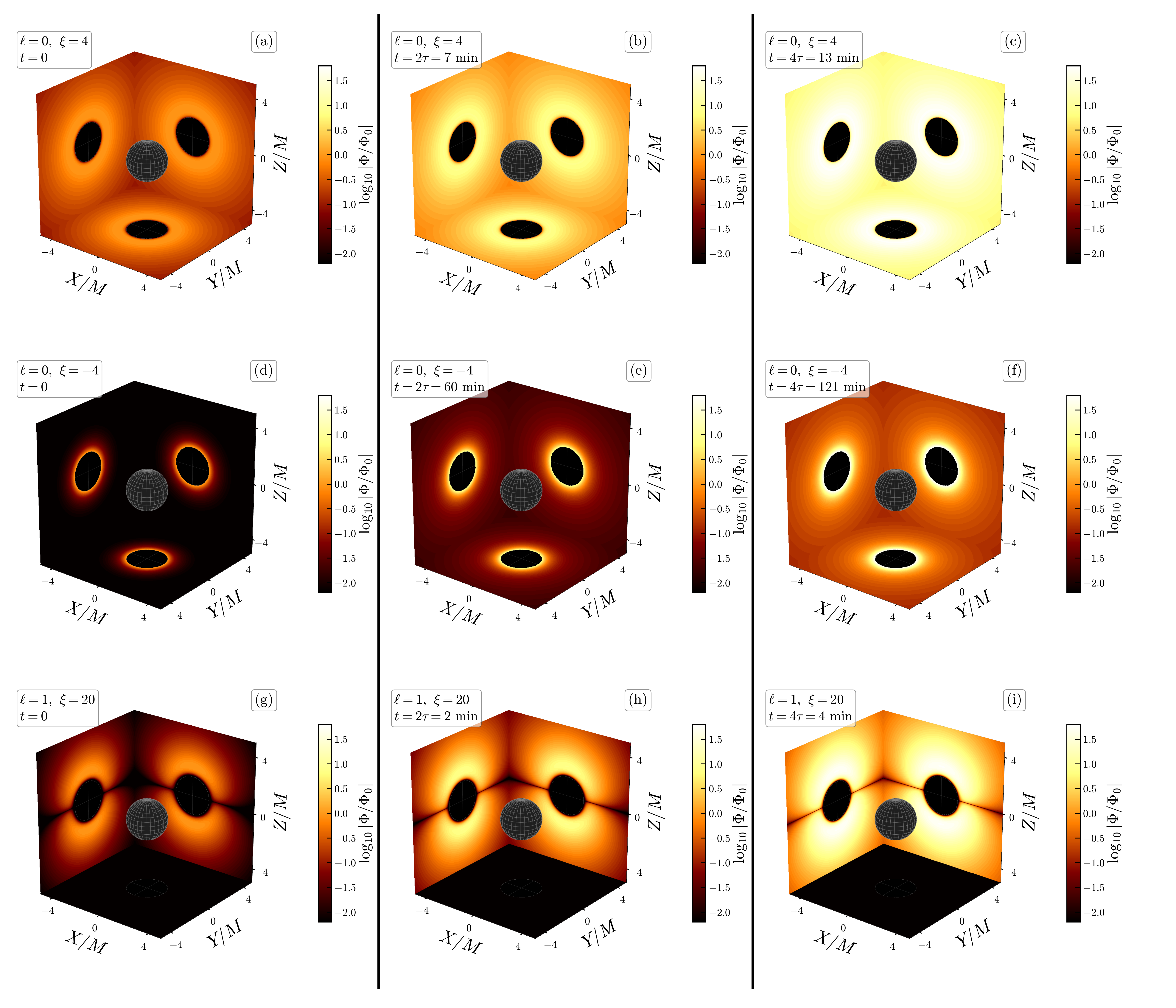}
\caption{Growing scalar modes at $h/M=0.388$ in the three coordinate planes through the center, drawn on the walls of the box, with the horizon as the central sphere. Rows: monopole with $\xi=4$ (a)--(c), monopole with $\xi=-4$ (d)--(f) and dipole with $\xi=20$ (g)--(i). Columns: $t=0$, $2\tau$ and $4\tau$, where $\tau$ is the e-folding time of each mode and the minutes refer to the mass of Sgr~A$^*$. The amplitude is normalized to the maximum of each mode at $t=0$; the dark floor in the bottom row is the nodal plane of the dipole.}
\label{fig:modes3d}
\end{figure*}

Figures~\ref{fig:halomaps} and \ref{fig:modes3d} show the same physics in physical space, with lengths in units of the total mass. Figure~\ref{fig:halomaps} maps the equatorial plane for three halo scales. The top row is the halo density, which is concentrated within a few $M$ of the horizon. The middle row is the magnitude of the Ricci scalar together with the circle $r=4h$ on which it changes sign: at $h/M=0.300$ this circle lies behind the horizon, and at $0.385$ and $0.388$ it has moved outside, which exposes the thin shell of positive curvature. The bottom row is the growing mode for $\xi=4$. It is nodeless and reaches well beyond the photon sphere, and its growth rate is $h\sigma=0.0086$ at $h/M=0.300$ and $0.041$ at the two larger scales. Figure~\ref{fig:modes3d} follows three growing modes of the $h/M=0.388$ geometry in time, in three orthogonal slices through the center, with the times quoted for the mass of Sgr~A$^*$. The positive-coupling monopole, $\xi=4$, has $\tau=9.5\,GM/c^3$, or 3.3 minutes, and fills the region outside the photon sphere. The negative-coupling monopole, $\xi=-4$, has $\tau=85.5\,GM/c^3$, or 30 minutes, and hugs the horizon, where the positive-curvature shell sits. The dipole at $\xi=20$ has $\tau=2.8\,GM/c^3$, or one minute, with a nodal plane at the equator and two lobes along the axis. These are eigenmodes of the linear problem: the spatial profile is fixed and the amplitude grows as $\ee^{t/\tau}$, by a factor of 55 after four e-folding times. They are not a nonlinear evolution. A scalar mass slows the growth without changing this picture: on the range $0\leq\xi\leq12$ the largest monopole growth rate falls from $0.119$ for the massless field to $0.087$ for $\mu h=0.2$, and no massive or higher-multipole sector becomes unstable before the massless monopole does, as Eq.~\eqref{ordering} requires.

\section{Conclusions}\label{sec:conclusions}
The exponential Einasto geometry admits two channels of curvature-induced scalar instability, and the quantity that separates them is the trace of the halo stress tensor, whose sign changes at $r=4h$. Negative coupling is harmless whenever that radius lies behind the event horizon. Once $a$ exceeds $a_4=0.3809483472$ the positive-curvature shell is exposed and a sufficiently negative coupling destabilizes the massless monopole, while positive coupling finds an attractive outer region for every halo scale on the black-hole branch. The two variational endpoints delimit one interval of stable couplings. Its negative endpoint diverges as $(4-x_+)^{-2}$ with a known prefactor when the shell first emerges, and at extremality it equals the Breitenlohner--Freedman coupling $-0.2806033505$ for the massless monopole, an equality that the global positivity argument establishes for every mass and multipole. The positive extremal threshold, about $2.16269$, shows that a throat that satisfies the Breitenlohner--Freedman bound does not guarantee a stable exterior.

In physical units the instability is fast. A mode of an object with the mass of Sgr~A$^*$ grows in six minutes to one hour for the couplings of Table~\ref{tab:times}, and the growth-rate maps show that this holds across the unstable region and not only at isolated points. The geometry that hosts these modes is, at present, observationally indistinguishable from a Schwarzschild black hole of the same mass: its shadow diameter differs by at most $0.23M$, about one sixth of the EHT uncertainty, because less than three hundredths of the mass lies outside the photon sphere, and the stellar-orbit limit on extended mass does not reach matter this close to the horizon.

The comparison with neutron stars gives the couplings a scale. The halo and the star are two realizations of a sign-changing trace, with the positive and negative regions in opposite radial order, and the linear problems coincide under $\xi=\beta_0/2$. The pulsar-timing exclusion then removes the negative channel except for halo scales within $\Delta a\simeq4\times10^{-4}$ of extremality, whereas the positive channel remains open and sets in at couplings about four times smaller than in a stiff polytropic star. The analysis is confined to a quadratic scalar probe on a fixed background. It does not establish a nonlinear scalarized solution, which would require a dynamical model of the anisotropic halo and a choice of the nonlinear scalar interactions.

In the near future, we plan to follow the unstable modes into the nonlinear regime with a time evolution of the coupled scalar and halo, to decide between scalarization and collapse as the end state. A second task is the rotating counterpart of the geometry, where the spin enters both the shadow and the curvature profile and where the spin measurements of Sgr~A$^*$ and M87$^*$ can be brought in. We also intend to compute the ringdown spectrum of the nonminimally coupled field on the stable side of the onset curves, to learn whether the approach to threshold leaves a signature that next-generation imaging arrays and space-based gravitational-wave detectors could detect.

\section*{CRediT authorship contribution statement}
\textbf{Erdem Sucu:} Conceptualization, Methodology, Formal analysis, Investigation, Visualization, Writing -- original draft, Writing -- review \& editing. \textbf{\.{I}zzet Sakall{\i}:} Conceptualization, Methodology, Formal analysis, Investigation, Visualization, Writing -- original draft, Writing -- review \& editing.

\section*{Declaration of competing interest}
The authors declare that they have no known competing financial interests or personal relationships that could have appeared to influence the work reported in this paper.

\section*{Data availability}
The observational values used in Sec.~\ref{sec:astro} are taken from the cited publications. The numerical data behind the figures and tables and the computational worksheets are available from the corresponding author upon reasonable request.

\begin{acknowledgments}
\.{I}.~S. is grateful to EMU, T\"{U}B\.{I}TAK, ANKOS and SCOAP3 for support and acknowledges the networking support of COST Actions CA18108, CA22113, CA21106, CA23130, CA23115, and CA21136.
\end{acknowledgments}

\IfFileExists{unsrtnat_linkizzet.bst}{\bibliographystyle{unsrtnat_linkizzet}}{\bibliographystyle{apsrev4-2}}
\IfFileExists{ref.bib}{\bibliography{ref}}{}

@article{Laverda:2026slq,
    author = "Laverda, Giorgio and Mendes, Tom{\'a}s and Rubio, Javier",
    title = "{Tachyonic gravitational dark matter production after inflation}",
    eprint = "2601.07670",
    archivePrefix = "arXiv",
    primaryClass = "astro-ph.CO",
    reportNumber = "IPARCOS-UCM-26-001",
    doi = "10.1088/1475-7516/2026/05/053",
    journal = "JCAP",
    volume = "05",
    pages = "053",
    year = "2026"
}

@article{Konoplya2026,
  author = {R. A. Konoplya and A. Zhidenko},
  title = {Dark matter halo as a source of regular black-hole geometries},
  journal = {Phys. Rev. D},
  volume = {113},
  pages = {043011},
  year = {2026},
  doi = {10.1103/7ptp-9j1t}
}

@article{Dymnikova1992,
  author = {I. Dymnikova},
  title = {Vacuum nonsingular black hole},
  journal = {Gen. Relativ. Gravit.},
  volume = {24},
  pages = {235},
  year = {1992}
}

@article{Hayward2006,
  author = {S. A. Hayward},
  title = {Formation and evaporation of nonsingular black holes},
  journal = {Phys. Rev. Lett.},
  volume = {96},
  pages = {031103},
  year = {2006},
  doi = {10.1103/PhysRevLett.96.031103}
}

@article{Borde1997,
  author = {A. Borde},
  title = {Regular black holes and topology change},
  journal = {Phys. Rev. D},
  volume = {55},
  pages = {7615},
  year = {1997},
  doi = {10.1103/PhysRevD.55.7615}
}

@article{Ayon1998,
  author = {E. Ayón-Beato and A. García},
  title = {Regular black hole in general relativity coupled to nonlinear electrodynamics},
  journal = {Phys. Rev. Lett.},
  volume = {80},
  pages = {5056},
  year = {1998},
  doi = {10.1103/PhysRevLett.80.5056}
}

@article{Bronnikov2001,
  author = {K. A. Bronnikov},
  title = {Regular magnetic black holes and monopoles from nonlinear electrodynamics},
  journal = {Phys. Rev. D},
  volume = {63},
  pages = {044005},
  year = {2001},
  doi = {10.1103/PhysRevD.63.044005}
}

@article{Simpson2019,
  author = {A. Simpson and M. Visser},
  title = {Black-bounce to traversable wormhole},
  journal = {JCAP},
  volume = {2019},
  number = {02},
  pages = {042},
  year = {2019},
  doi = {10.1088/1475-7516/2019/02/042}
}

@article{Lan2023,
  author = {C. Lan and H. Yang and Y. Guo and Y.-G. Miao},
  journal = {Int. J. Theor. Phys.},
  volume = {62},
  pages = {202},
  year = {2023}
}

@article{Einasto1965,
  author = {J. Einasto},
  journal = {Tr. Astrofiz. Inst. Alma-Ata},
  volume = {5},
  pages = {87},
  year = {1965}
}

@article{Retana2012,
  author = {E. Retana-Montenegro and E. Van Hese and G. Gentile and M. Baes and F. Frutos-Alfaro},
  title = {Analytical properties of Einasto dark matter haloes},
  journal = {Astron. Astrophys.},
  volume = {540},
  pages = {A70},
  year = {2012},
  doi = {10.1051/0004-6361/201118543}
}

@article{Baes2022,
  author = {M. Baes},
  journal = {Astron. Astrophys.},
  volume = {667},
  pages = {A47},
  year = {2022}
}

@article{Cardoso2022,
  author = {V. Cardoso and K. Destounis and F. Duque and R. P. Macedo and A. Maselli},
  title = {Black holes in galaxies: Environmental impact on gravitational-wave generation and propagation},
  journal = {Phys. Rev. D},
  volume = {105},
  pages = {L061501},
  year = {2022},
  doi = {10.1103/PhysRevD.105.L061501}
}

@article{Konoplya2022,
  author = {R. A. Konoplya and A. Zhidenko},
  journal = {Astrophys. J.},
  volume = {933},
  pages = {166},
  year = {2022}
}

@misc{Bolokhov2026,
  author = {S. V. Bolokhov},
  title = {Quasinormal Modes and Grey-Body Factors of Scalar, Electromagnetic and Dirac Fields Around Einasto-Supported Regular Black Holes},
  year = {2026},
  eprint = {2603.22310},
  archivePrefix = {arXiv},
  primaryClass = {gr-qc}
}

@article{Bekenstein1972,
  author = {J. D. Bekenstein},
  title = {Transcendence of the law of baryon-number conservation in black-hole physics},
  journal = {Phys. Rev. Lett.},
  volume = {28},
  pages = {452},
  year = {1972},
  doi = {10.1103/PhysRevLett.28.452}
}

@article{Bekenstein1995,
  author = {J. D. Bekenstein},
  title = {Novel no-scalar-hair theorem for black holes},
  journal = {Phys. Rev. D},
  volume = {51},
  pages = {R6608},
  year = {1995},
  doi = {10.1103/PhysRevD.51.R6608}
}

@article{Mayo1996,
  author = {A. E. Mayo and J. D. Bekenstein},
  title = {No hair for spherical black holes: Charged and nonminimally coupled scalar field with self-interaction},
  journal = {Phys. Rev. D},
  volume = {54},
  pages = {5059},
  year = {1996},
  doi = {10.1103/PhysRevD.54.5059}
}

@article{Sotiriou2012,
  author = {T. P. Sotiriou and V. Faraoni},
  title = {Black holes in scalar-tensor gravity},
  journal = {Phys. Rev. Lett.},
  volume = {108},
  pages = {081103},
  year = {2012},
  doi = {10.1103/PhysRevLett.108.081103}
}

@article{Damour1993,
  author = {T. Damour and G. Esposito-Farèse},
  title = {Nonperturbative strong-field effects in tensor-scalar theories of gravitation},
  journal = {Phys. Rev. Lett.},
  volume = {70},
  pages = {2220},
  year = {1993},
  doi = {10.1103/PhysRevLett.70.2220}
}

@article{DonevaReview,
  author = {D. D. Doneva and F. M. Ramazanoğlu and H. O. Silva and T. P. Sotiriou and S. S. Yazadjiev},
  title = {Spontaneous scalarization},
  journal = {Rev. Mod. Phys.},
  volume = {96},
  pages = {015004},
  year = {2024},
  doi = {10.1103/RevModPhys.96.015004}
}

@article{Cardoso2013a,
  author = {V. Cardoso and I. P. Carucci and P. Pani and T. P. Sotiriou},
  title = {Black holes with surrounding matter in scalar-tensor theories},
  journal = {Phys. Rev. Lett.},
  volume = {111},
  pages = {111101},
  year = {2013},
  doi = {10.1103/PhysRevLett.111.111101}
}

@article{Cardoso2013b,
  author = {V. Cardoso and I. P. Carucci and P. Pani and T. P. Sotiriou},
  title = {Matter around Kerr black holes in scalar-tensor theories: Scalarization and superradiant instability},
  journal = {Phys. Rev. D},
  volume = {88},
  pages = {044056},
  year = {2013},
  doi = {10.1103/PhysRevD.88.044056}
}

@article{Herdeiro2019,
  author = {C. A. R. Herdeiro and E. Radu},
  title = {Black hole scalarization from the breakdown of scale invariance},
  journal = {Phys. Rev. D},
  volume = {99},
  pages = {084039},
  year = {2019},
  doi = {10.1103/PhysRevD.99.084039}
}

@article{Silva2018,
  author = {H. O. Silva and J. Sakstein and L. Gualtieri and T. P. Sotiriou and E. Berti},
  title = {Spontaneous scalarization of black holes and compact stars from a Gauss-Bonnet coupling},
  journal = {Phys. Rev. Lett.},
  volume = {120},
  pages = {131104},
  year = {2018},
  doi = {10.1103/PhysRevLett.120.131104}
}

@article{Doneva2018,
  author = {D. D. Doneva and S. S. Yazadjiev},
  title = {New Gauss-Bonnet black holes with curvature-induced scalarization in extended scalar-tensor theories},
  journal = {Phys. Rev. Lett.},
  volume = {120},
  pages = {131103},
  year = {2018},
  doi = {10.1103/PhysRevLett.120.131103}
}

@article{Antoniou2018,
  author = {G. Antoniou and A. Bakopoulos and P. Kanti},
  title = {Evasion of no-hair theorems and novel black-hole solutions in Gauss-Bonnet theories},
  journal = {Phys. Rev. Lett.},
  volume = {120},
  pages = {131102},
  year = {2018},
  doi = {10.1103/PhysRevLett.120.131102}
}

@article{Herdeiro2018,
  author = {C. A. R. Herdeiro and E. Radu and N. Sanchis-Gual and J. A. Font},
  title = {Spontaneous scalarization of charged black holes},
  journal = {Phys. Rev. Lett.},
  volume = {121},
  pages = {101102},
  year = {2018},
  doi = {10.1103/PhysRevLett.121.101102}
}

@article{Doneva2021,
  author = {D. D. Doneva and S. S. Yazadjiev},
  title = {Dynamics of the nonrotating and rotating black hole scalarization},
  journal = {Phys. Rev. D},
  volume = {103},
  pages = {064024},
  year = {2021},
  doi = {10.1103/PhysRevD.103.064024}
}

@article{Kokkotas1999,
  author = {K. D. Kokkotas and B. G. Schmidt},
  title = {Quasi-normal modes of stars and black holes},
  journal = {Living Rev. Relativ.},
  volume = {2},
  pages = {2},
  year = {1999},
  doi = {10.12942/lrr-1999-2}
}

@article{Berti2009,
  author = {E. Berti and V. Cardoso and A. O. Starinets},
  title = {Quasinormal modes of black holes and black branes},
  journal = {Class. Quantum Grav.},
  volume = {26},
  pages = {163001},
  year = {2009},
  doi = {10.1088/0264-9381/26/16/163001}
}

@article{KZ2011,
  author = {R. A. Konoplya and A. Zhidenko},
  title = {Quasinormal modes of black holes: From astrophysics to string theory},
  journal = {Rev. Mod. Phys.},
  volume = {83},
  pages = {793},
  year = {2011},
  doi = {10.1103/RevModPhys.83.793}
}

@article{Kimura2017,
  author = {M. Kimura},
  title = {A simple test for stability of black hole by S-deformation},
  journal = {Class. Quantum Grav.},
  volume = {34},
  pages = {235007},
  year = {2017}
}

@article{Kimura2019,
  author = {M. Kimura and T. Tanaka},
  title = {Stability analysis of black holes by the S-deformation method for coupled systems},
  journal = {Class. Quantum Grav.},
  volume = {36},
  pages = {055005},
  year = {2019},
  doi = {10.1088/1361-6382/ab0193}
}

@article{Simon1976,
  author = {B. Simon},
  title = {The bound state of weakly coupled Schrödinger operators in one and two dimensions},
  journal = {Ann. Phys. (N.Y.)},
  volume = {97},
  pages = {279},
  year = {1976},
  doi = {10.1016/0003-4916(76)90038-5}
}

@article{Simon1977,
  author = {B. Simon},
  title = {On the bound state of Schrödinger operators in one dimension},
  journal = {Ann. Phys. (N.Y.)},
  volume = {108},
  pages = {288},
  year = {1977}
}

@article{BF1982a,
  author = {P. Breitenlohner and D. Z. Freedman},
  title = {Positive energy in anti-de Sitter backgrounds and gauged extended supergravity},
  journal = {Phys. Lett. B},
  volume = {115},
  pages = {197},
  year = {1982},
  doi = {10.1016/0370-2693(82)90643-8}
}

@article{BF1982b,
  author = {P. Breitenlohner and D. Z. Freedman},
  title = {Stability in gauged extended supergravity},
  journal = {Ann. Phys. (N.Y.)},
  volume = {144},
  pages = {249},
  year = {1982},
  doi = {10.1016/0003-4916(82)90116-6}
}

@article{Kunduri2013,
  author = {H. K. Kunduri and J. Lucietti},
  title = {Classification of near-horizon geometries of extremal black holes},
  journal = {Living Rev. Relativ.},
  volume = {16},
  pages = {8},
  year = {2013},
  doi = {10.12942/lrr-2013-8}
}

@article{Durkee2011,
  author = {M. Durkee and H. S. Reall},
  title = {Perturbations of near-horizon geometries and instabilities of Myers-Perry black holes},
  journal = {Phys. Rev. D},
  volume = {83},
  pages = {104044},
  year = {2011},
  doi = {10.1103/PhysRevD.83.104044}
}

@article{Lucietti2012,
  author = {J. Lucietti and H. S. Reall},
  title = {Gravitational instability of an extreme Kerr black hole},
  journal = {Phys. Rev. D},
  volume = {86},
  pages = {104030},
  year = {2012},
  doi = {10.1103/PhysRevD.86.104030}
}

@article{Aretakis2011,
  author = {S. Aretakis},
  title = {Stability and instability of extreme Reissner-Nordström black hole spacetimes for linear scalar perturbations I},
  journal = {Commun. Math. Phys.},
  volume = {307},
  pages = {17},
  year = {2011}
}

@article{Aretakis2015,
  author = {S. Aretakis},
  title = {Horizon instability of extremal black holes},
  journal = {Adv. Theor. Math. Phys.},
  volume = {19},
  pages = {507},
  year = {2015}
}

@article{Lucietti2013,
  author = {J. Lucietti and K. Murata and H. S. Reall and N. Tanahashi},
  title = {On the horizon instability of an extreme Reissner-Nordström black hole},
  journal = {JHEP},
  volume = {2013},
  number = {03},
  pages = {035},
  year = {2013},
  doi = {10.1007/JHEP03(2013)035}
}

@article{Gralla2018,
  author = {S. E. Gralla and P. Zimmerman},
  title = {Scaling and universality in extremal black hole perturbations},
  journal = {JHEP},
  volume = {2018},
  number = {06},
  pages = {061},
  year = {2018},
  doi = {10.1007/JHEP06(2018)061}
}

@article{Hod2020,
  author = {S. Hod},
  title = {Analytic treatment of near-extremal charged black holes supporting non-minimally coupled massless scalar clouds},
  journal = {Eur. Phys. J. C},
  volume = {80},
  pages = {1150},
  year = {2020},
  doi = {10.1140/epjc/s10052-020-08723-z}
}

@book{Hairer1993,
  author = {E. Hairer and S. P. N{\o}rsett and G. Wanner},
  title = {Solving Ordinary Differential Equations I: Nonstiff Problems},
  year = {1993},
  publisher = {Springer}
}

@book{Wald1994,
  author = {R. M. Wald},
  title = {Quantum Field Theory in Curved Spacetime and Black Hole Thermodynamics},
  year = {1994},
  publisher = {University of Chicago Press}
}

@book{ReedSimon1978,
  author = {M. Reed and B. Simon},
  title = {Methods of Modern Mathematical Physics IV: Analysis of Operators},
  year = {1978},
  publisher = {Academic Press}
}

@article{Case1950,
  author = {K. M. Case},
  title = {Singular potentials},
  journal = {Phys. Rev.},
  volume = {80},
  pages = {797},
  year = {1950},
  doi = {10.1103/PhysRev.80.797}
}

@article{Alshammari2025,
  author = {M. Alshammari and S. Alshammari and S. Khan and M. Mossa Al-Sawalha},
  title = {Einasto-core generalization of the Dymnikova regular black hole metric},
  journal = {Eur. Phys. J. C}, volume = {85}, pages = {1402}, year = {2025}, doi = {10.1140/epjc/s10052-025-15159-w}
}

@article{Lutfuoglu2026,
  author = {B. C. Lütfüoğlu and J. Rayimbaev and S. Murodov and M. Abdullaev and M. Akhmedov},
  title = {Ringing Regularity: Gravitational Perturbations and Quasinormal Modes of Einasto-Supported Black Holes},
  journal = {Annals of Physics}, volume = {494}, pages = {170664}, doi = {10.1016/j.aop.2026.170664}, year = {2026}, eprint = {2602.20601}, archivePrefix = {arXiv}, primaryClass = {gr-qc}
}

@article{Skvortsova2026,
  author = {M. Skvortsova}, title = {Long-Lived Quasinormal Frequencies for Regular Black Hole Supported by the Einasto Profile in the Presence of the Magnetic Field},
  journal = {Fortschr. Phys.}, volume = {74}, pages = {e70142}, year = {2026}, doi = {10.1002/prop.70142}
}

@article{Errehymy2026,
  author = {A. Errehymy and S. Hansraj and C. Hansraj},
  title = {Observational limits on {E}inasto dark matter parameters from {E}vent {H}orizon {T}elescope images of {Sgr A$^*$} and {M87$^*$}},
  journal = {Astrophys. J.},
  volume = {1008},
  pages = {78},
  year = {2026},
  doi = {10.3847/1538-4357/ae88f0}
}

@article{Mendes2016,
  author = {R. F. P. Mendes and N. Ortiz},
  title = {Highly compact neutron stars in scalar-tensor theories of gravity: Spontaneous scalarization versus gravitational collapse},
  journal = {Phys. Rev. D},
  volume = {93},
  pages = {124035},
  year = {2016},
  doi = {10.1103/PhysRevD.93.124035}
}

@article{Podkowka2018,
  author = {D. M. Podkowka and R. F. P. Mendes and E. Poisson},
  title = {Trace of the energy-momentum tensor and macroscopic properties of neutron stars},
  journal = {Phys. Rev. D},
  volume = {98},
  pages = {064057},
  year = {2018},
  doi = {10.1103/PhysRevD.98.064057}
}

@article{Zhao2022,
  author = {J. Zhao and P. C. C. Freire and M. Kramer and L. Shao and N. Wex},
  title = {Closing a spontaneous-scalarization window with binary pulsars},
  journal = {Class. Quantum Grav.},
  volume = {39},
  pages = {11LT01},
  year = {2022},
  doi = {10.1088/1361-6382/ac69a3}
}

@article{GRAVITY2024,
  author = {{GRAVITY Collaboration} and K. Abd El Dayem and others},
  title = {Improving constraints on the extended mass distribution in the {G}alactic center with stellar orbits},
  journal = {Astron. Astrophys.},
  volume = {692},
  pages = {A242},
  year = {2024},
  doi = {10.1051/0004-6361/202452274}
}

@article{Atkins2013,
  author = {M. Atkins and X. Calmet},
  title = {Bounds on the nonminimal coupling of the {H}iggs boson to gravity},
  journal = {Phys. Rev. Lett.},
  volume = {110},
  pages = {051301},
  year = {2013},
  doi = {10.1103/PhysRevLett.110.051301}
}
\end{document}